\documentclass[english,11pt,a4paper]{article}
\usepackage[english]{babel}
\usepackage{latexsym,amssymb,amsmath,amsfonts,amscd,epsfig,amsthm,color,mathrsfs}

\usepackage{aliascnt}
\usepackage{graphicx}
\usepackage{tikz}
\usepackage{quantikz}
\usepackage{float}
\usepackage[left=2.3cm,right=2.3cm,top=2.3cm,bottom=2.3cm]{geometry}
\usepackage{ifthen}
\usepackage{colonequals}
\usepackage{array}
\usepackage{todonotes}
\usepackage{tikz}
\usetikzlibrary{decorations.pathreplacing}

\usepackage{booktabs}
\usepackage{tabularx}

\makeatletter
\newtheorem*{rep@theorem}{\rep@title}
\newcommand{\newreptheorem}[2]{%
\newenvironment{rep#1}[1]{%
 \def\rep@title{#2 \ref*{##1}}%
 \begin{rep@theorem}}%
 {\end{rep@theorem}}}
\makeatother

\usepackage{hyperref}
\hypersetup{
    bookmarksnumbered=true, 
    unicode=false, 
    pdfstartview={FitH}, 
    pdftitle={}, 
    pdfauthor={}, 
    pdfsubject={}, 
    pdfcreator={}, 
    pdfproducer={},
    pdfkeywords={}, 
    pdfnewwindow=true, 
    colorlinks=true, 
    linkcolor=blue, 
    citecolor=blue,
    filecolor=blue, 
    urlcolor=blue 
}

\usepackage[capitalise,nameinlink]{cleveref}
\Crefname{section}{Section}{Sections}

\newtheorem{theorem}{Theorem}[section]

\newaliascnt{definition}{theorem}
\newtheorem{definition}[definition]{Definition}
\aliascntresetthe{definition}
\Crefname{definition}{Definition}{Definitions}

\newaliascnt{lemma}{theorem}
\newtheorem{lemma}[lemma]{Lemma}
\aliascntresetthe{lemma}
\Crefname{lemma}{Lemma}{Lemmas}

\newaliascnt{proposition}{theorem}

\aliascntresetthe{proposition}
\Crefname{proposition}{Proposition}{Propositions}

\newaliascnt{corollary}{theorem}
\newtheorem{corollary}[corollary]{Corollary}
\aliascntresetthe{corollary}
\Crefname{corollary}{Corollary}{Corollaries}

\newaliascnt{claim}{theorem}
\newtheorem{claim}[claim]{Claim}
\aliascntresetthe{claim}
\Crefname{claim}{Claim}{Claims}

\newaliascnt{example}{theorem}

\aliascntresetthe{example}
\Crefname{example}{Example}{Examples}

\newaliascnt{conjecture}{theorem}

\aliascntresetthe{conjecture}
\Crefname{conjecture}{Conjecture}{Conjectures}

\newaliascnt{aside}{theorem}

\aliascntresetthe{aside}
\Crefname{aside}{Aside}{Asides}

\newaliascnt{remark}{theorem}
\newtheorem{remark}[remark]{Remark}
\aliascntresetthe{remark}
\Crefname{remark}{Remark}{Remarks}

\def\ket#1{{\lvert}#1\rangle}

\def\bra#1{{\langle}#1\rvert}
\def\braket#1#2{{{\langle}#1\vert}#2\rangle}

\def\norm#1{\left\| #1 \right\|}

\newcommand{\eps}{\varepsilon}

\newcommand{\CC}{\mathbb{C}}
\newcommand{\ZZ}{\mathbb{Z}}

\renewcommand{\(}{\left(}

\newcommand{\defeq}{\colonequals}
\newcommand{\ketbra}[2]{|{#1}\rangle\!\langle{#2}|}

\newcommand{\QFT}{\mathsf{QFT}}
\newcommand{\RND}{\mathsf{RND}}
\newcommand{\Dec}{\mathsf{Dec}}
\newcommand{\CDec}{\mathsf{CDec}}

\newcommand{\SWAP}{\mathsf{SWAP}}
\newcommand{\Unif}{\mathsf{Unif}}
\newcommand{\PE}{\mathsf{PE}}

\title{Exact transducers from approximate unitaries\\ with an application to the quantum Fourier transform}
\author{Chris de Hart\thanks{QLever} \and Stacey Jeffery\thanks{QLever and QuSoft, CWI \& University of Amsterdam}}
\date{December 28, 2026}

\begin{document}

\maketitle

\begin{abstract}
Transducers are a model of quantum computation that can sometimes represent bounded-error quantum computations exactly. An advantage of this is that approximate computations often require fewer resources than exact ones, or even ones with smaller error, and exact representations of these objects allow many of them to be combined into a single computation without errors adding up. We show how, given an approximate implementation of any unitary $U$, as well as the ability to copy the states $\{U\ket{a}\}_a$ where $\{\ket{a}\}_a$ is the computational basis, we can get an exact transducer for $U$. We apply this to get an exact transducer for the quantum Fourier transform ${\sf QFT}_q$ over a cyclic group of any order $q$ whose complexity is asymptotically the same as any approximate implementation of ${\sf QFT}_q$. For example, for $q=2^n$, the best exact implementation of ${\sf QFT}_q$ uses $O({\bf M}(n))$ gates, where ${\bf M}(n)$ is the complexity of multiplying two $n$-bit integers; our exact transducer has complexity $O(\frac{n}{\log n}{\bf M}(\log n))$, or even $O(n)$ if a recently claimed linear time approximation for ${\sf QFT}_{2^n}$ can be verified. An exact transducer is not the same as an exact circuit for ${\sf QFT}_q$, but we would posit that for most purposes, it is just as good.
\end{abstract}

\section{Introduction}

\subsection{Exact Transducers}

Transducers~\cite{belovs2024transducers} are a model of quantum computation that is universal in the sense that any unitary quantum computation can be represented as a transducer (there are multiple possibilities for doing so), and any transducer can be mapped back to a bounded-error quantum algorithm. The advantage of representing a quantum algorithm as a transducer is that transducers compose well.  

One reason transducers compose well is that often even a bounded-error quantum computation can be represented by an exact transducer. This exact transducer will still be mapped back to a bounded-error quantum algorithm, so this does not allow one to turn a bounded-error quantum algorithm into an exact quantum algorithm. 
However, exact transducers can be composed without errors adding up, so there is no need for techniques, like majority voting (where possible), to bring errors down. This is convenient, but also often more efficient since majority voting, for example, incurs logarithmic overhead. In fact, composition may be the only practical reason to care about the distinction between exact and bounded-error algorithms. While an exact transducer can't be run as an exact circuit on quantum hardware, in practice, due to the presence of hardware noise, neither can an exact circuit! This is what we mean by the claim that exact transducers are just as good, for most purposes, as exact algorithms. 

Any bounded-error quantum algorithm that computes a classical string, in the sense that there is an answer register $\cal A$ such that measuring $\cal A$ would yield some answer string $a$ with probability at least (say) $2/3$, can be \emph{purified}, meaning it can be mapped to a transducer that computes $a$ \emph{exactly}, with only constant overhead. This means that bounded-error quantum algorithms of this form can be composed without incurring the logarithmic factors one would get from majority voting, even while such log factors are unavoidable in general when composing bounded-error randomized algorithms~\cite{blais2019separation,brody2023StrongXOR}.

However, not all bounded-error quantum algorithms have the above form. One example is phase estimation, where there are multiple ``correct'' answers, and it is possible that two are equally likely, so that no one string would be measured with probability greater than $1/2$. While the above purification result does not apply directly to this setting, an exact transducer for phase estimation is given in~\cite{jeffery2026groundStatePrep}. 

Another example is the one we consider in this work: the quantum Fourier transform. There are methods of approximately implementing a quantum Fourier transform
$\ket{a}\mapsto \ket{\tilde\psi_a},$
where $\ket{\psi_a}$ denotes a Fourier basis state, and $\ket{\tilde\psi_a}$ some approximation of it, that are cheaper than any known exact implementation, at least when the modulus is a power of 2 (see \Cref{sec:intro-QFT}). Majority voting or the above described purification do not directly apply here, since measuring $\ket{\psi_a}$ in the computational basis would actually yield a uniform group element. 

We may ask, generally, can we purify any bounded-error quantum algorithm? That is, suppose we want to implement a unitary $U$, and instead can implement a unitary $\tilde{U}$ with $\tilde{U}\approx U$ by some notion of closeness.
Can we purify $\tilde{U}$ to get an exact transducer for $U$? 

Without some extra assumption, the answer is surely no. The unitary $U$ is not even well-defined from the problem statement: what lets us distinguish $U$ from the infinitely many other unitaries equally close to $\tilde{U}$? In order to have any hope of getting behaviour that is closer to $U$, we either need an assumption that $U$ is of a special form that makes it unique within the ball around $\tilde{U}$, like in the case of a classical answer register described above; or for general unitaries, we
would need some operation that is unique to $U$ -- some operation that lets us ``get a handle'' on $U$. The most natural such operation would be $U$ itself, but that is precisely what we're trying to implement, so assuming access to $U$ is far too powerful. Here we consider a weaker alternative: the ability to copy the states of the orthonormal basis $\{\ket{\psi_a}\defeq U\ket{a}\}_a$. Concretely, if $U$ acts on $\mathbb{C}^N$, we assume we can implement an operation ${\sf UCOPY}$ on $\mathbb{C}^N\otimes\mathbb{C}^N$ that acts, for all $a\in\{0,\dots,N-1\}$, as:
$${\sf UCOPY}\ket{\psi_a}\ket{0}=\ket{\psi_a}\ket{\psi_a}.$$
We show that under this assumption, we can purify an approximate implementation of $U$:
\begin{theorem}[Main Theorem, Informal]\label{thm:main-informal-queries}
    Let $U$ and $\tilde{U}$ be as above. There is a transducer $S$ for the action $U$ that can be implemented using $O(1)$ calls to $\tilde{U}$, $\tilde{U}^\dagger$, ${\sf UCOPY}$ and ${\sf UCOPY}^\dagger$, with transduction complexity (see \Cref{sec:prelim}) $O(1)$. This does not count additional gates.
\end{theorem}
In fact, the closeness condition we require on $U$ and $\tilde{U}$ is rather weak: $\tilde{U}$ may act on an ancilla space ${\cal N}$, and for every $a$, $|\bra{\psi_a}\otimes\bra{0}_{\cal N} \tilde{U} \ket{a}\otimes\ket{0}_{\cal N}|^2$ must be bounded above $1/2$ by a constant, which is strictly weaker than requiring $\norm{\tilde{U}-U\otimes I_{\cal N}}^2$ be bounded below $1/2$ by a constant (see \Cref{rem:informal}). 
For a formal statement, see \Cref{thm:main}. In the informal version, we have not counted additional gates beyond the queries to the given operations, and now seems like a good time to mention that the additional gate complexity is infinite. That's because, like other purified transducers, $S$ is infinite dimensional, involving several infinite \emph{counter} registers that need to be incremented and decremented a constant number of times, which requires infinitely many gates in a standard gate model. Such an infinite transducer can be truncated at some finite value $D$, so that the costs associated with operations on the counter become $O(\log D)$, and if $D$ is chosen sufficiently large, \emph{this truncation introduces no additional error}. Informally, we have the following: 
\begin{theorem}[Main Theorem, Truncated, Informal]\label{thm:main-informal}
    Let $U$ and $\tilde{U}$ be as above. For any positive integer $D$, there is a transducer $S^{[D]}$ that can be implemented using $O(1)$ calls to $\tilde{U}$, $\tilde{U}^\dagger$, ${\sf UCOPY}$ and ${\sf UCOPY}^\dagger$, and $O(\log N+\log\dim{\cal N}+\log D)$ additional gates, with transduction complexity $O(1)$. If $S^{[D]}$ is ``used in an algorithm'' {at most $cD$ times, for a suitable constant $c>0$}, its behaviour will be \emph{identical} to that of $S$ from \Cref{thm:main-informal-queries}.
\end{theorem} 
We can reasonably assume that the $O(\log N+\log\dim{\cal N})$ in the complexity, representing the number of qubits on which $\tilde{U}$ acts, will be dominated by the gate complexity of implementing $\tilde{U}$ and ${\sf UCOPY}$.

A transducer is a unitary, and so, of course, there is some way of using $S^{[D]}$ just once that would not be identical to using $S$, since they are not the same unitary.
When we say $S^{[D]}$ is ``used in an algorithm'' we mean the following: We may combine $S^{[D]}$ with other transducers to get some composed transducer, but at the end of the day, to run a useful computation, we will make use of a particular algorithm (see \Cref{thm:transduction-alg}) that calls the final composed transducer some number $K$ of times, and $D$ should be chosen some constant factor larger than this $K$. 

This essentially means that any algorithm that uses poly$(N)$ calls to a subroutine for $U$ can make those subroutine calls at a cost that is within a constant factor of the cost of implementing $\tilde{U}$, plus the cost of implementing ${\sf UCOPY}$, which we assume to be $\Omega(\log N)$. Note that here $N$ is the dimension of $U$, which is exponential in the number of qubits, so poly$(N)$ calls to $U$ is a generous allowance.  

In particular, it is possible to efficiently copy Fourier basis states, and so our main result allows us to get an exact transducer for any Fourier transform over a cyclic group (and thus any Fourier transform over a finite Abelian group, given its decomposition into cyclic groups) with the complexity of any approximate implementation of that Fourier transform.  

\subsection{Quantum Fourier Transforms}\label{sec:intro-QFT}

The Quantum Fourier Transform (QFT) is one of the most important algorithmic primitives in quantum computing. It is used as a subroutine in Shor's algorithm \cite{shor1994Factoring}, phase estimation \cite{kitaev1996PhaseEst,cleve1997QAlgsRevisited} and algorithms for the finite Abelian hidden subgroup problem \cite{mosca1999hiddensubgroupproblemeigenvalue,Childs_2010}. Fix an integer $q \geq 2$. Let $n = \lceil \log_2(q)\rceil$ and let $\omega_q = e^{2\pi i/q}$. The QFT over $\mathbb{Z}_q$ is defined on an $n$-qubit basis state $\ket{a}$, where $a < q$, as
$$\QFT_q\ket{a} = \dfrac{1}{\sqrt{q}}\sum_{b=0}^{q-1}\omega_q^{ab}\ket{b} =: \ket{\psi_{q,a}}.$$

Numerous contributions have improved the complexity of exactly and approximately implementing ${\sf QFT}_q$, with some better results only applying to the special case that $q$ is a power of 2. These different results are difficult to compare, as they use slightly different gate models, and some work for any error $\eps$ and some for specific errors, but we attempt to give an overview, first for the case when $q=2^n$ for a positive integer $n$. 
Coppersmith \cite{coppersmith1994} gave a circuit for the exact QFT of order $2^n$ using $O(n^2)$ gates and a circuit that approximates a QFT of order $2^n$ using $O(n \log n)$ gates. An improvement for the exact construction was found using $O({\bf M}(n) \log n)$ gates in \cite{cleve2000fastparallelcircuitsquantum}, where ${\bf M}(n)$ is the classical complexity of multiplying {two} $n$-bit integers. This was recently improved to an exact circuit with $O({\bf M}(n))$ gates~\cite{kayal2026QFTFromMultiplication}. {Asymptotically, ${\bf M}(n)=O(n\log n)$~\cite{harvey2021IntegerMult}, and an algorithm with ${\bf M}(n)=o(n\log n)$ was recently claimed~\cite{openai2026IntegerMultBelowNlogN,harvey2026RecentlyProposed}, but the algorithms used in practice have complexity} $O(n\log n \log\log n)$~\cite{schoenhage1971Multiplication}. A series of works~\cite{ahokas2003ComplexityQFT,ahokas2004MScThesis,kayal2026QFTFromMultiplication} improved Coppersmith's approximate implementation, getting down to $O(\frac{n}{\log n}{\bf M}(\log n))$~\cite{kayal2026QFTFromMultiplication}. A very recent preprint even claims $O(n)$ complexity for approximating ${\sf QFT}_{2^n}$~\cite{mele2026LinearQFT}. They give a non-unitary circuit for this approximation, involving measurements, and it is not clear that this construction can be made coherent without introducing garbage in the same linear time; however they also refer to an as-yet-unverified AI-generated proof for a unitary approximation with the same complexity~\cite{ailinearqftapprox}.  

For arbitrary order $q$, an approximate circuit was first described by Kitaev in \cite{kitaev1996PhaseEst}, who showed how to use an approximate implementation of ${\sf QFT}_{2^{n+O(1)}}$ to get an approximation of ${\sf QFT}_q$ (see \Cref{sec:kitaev} for more detail). Specifically, we let $\tilde{\bf Q}_q$ denote the number of gates needed to implement ${\sf QFT}_q$ to within constant error in operator norm. Kitaev showed that 
\begin{equation}\label{eq:kitaev-intro}
\tilde{\bf Q}_q = O({\bf M}(n)+\tilde{\bf Q}_{2^{n+O(1)}}).
\end{equation}
This construction was later made exact using exact amplitude amplification in \cite{mosca2003exactquantumfouriertransforms}, though the exact construction needs an exact inverse QFT of order $2^{n+O(1)}$. Their construction gives\footnote{To the best of our knowledge -- the gate count is not explicitly stated in~\cite{mosca2003exactquantumfouriertransforms}.}:
\begin{equation}\label{eq:MZ-intro}
{\bf Q}_q = O({\bf M}(n)+{\bf Q}_{2^{n+O(1)}}),
\end{equation}
where for any $q$, ${\bf Q}_q$ is the number of gates needed to implement ${\sf QFT}_q$ exactly. While there was subsequent research on the exact~\cite{kuo2025QuantumBluestein} and approximate~\cite{hales2000improved,hales2002PhDThesis} complexities of ${\sf QFT}_q$ for arbitrary $q$, due to recent improvements for powers of 2, the current best complexities for arbitrary $q$ are based on applying Kitaev's method. Plugging in the result of~\cite{kayal2026QFTFromMultiplication} to \Cref{eq:kitaev-intro} gives:
$$\tilde{\bf Q}_q = O\left({\bf M}(n)+\frac{n}{\log n}{\bf M}(\log n)\right)=O({\bf M}(n)),$$
using, in the second equality, the standard assumption that ${\bf M}(n)/n$ is non-decreasing. If $\tilde{\bf Q}_{2^{n}}=O(n)$, as~\cite{mele2026LinearQFT,ailinearqftapprox} suggests, the ${\bf M}(n)$ term dominates, and there is no improvement. 
Plugging in the exact result of~\cite{kayal2026QFTFromMultiplication} to \Cref{eq:MZ-intro} gives:
$${\bf Q}_q = O({\bf M}(n)).$$

\paragraph{Transducers for QFT.}
In this work, we give two constructions for a transducer for $\QFT_q$. The first does not have better complexity than the best known exact QFT. The second gives a better complexity than the current best exact QFT for the case when $q$ is a power of 2.

First, in \Cref{sec:warm-up}, we give our first exact transducer for $\QFT_q$, which follows Kitaev's method. The only inexact step of this method is reading out the label $a$ from the state $\ket{\psi_{q,a}}$ using phase estimation, and we make this step exact by purifying it. This transducer has transduction complexity (see \Cref{sec:prelim}) $O(1)$, and costs $O({\bf M}(n)+\tilde{\textbf{Q}}_{2^{n+4}}+\log D)$ gates, where $D$ is a truncation parameter, as in \Cref{thm:main-informal}. As described in the previous section, $D$ can be taken proportional to the number of calls to the transducer, which we can {reasonably} assume is at most polynomial in $q$, making the $\log D$ term $O(n)$. 
$$\text{{\bf QFT Result 1:} an exact ${\sf QFT}_q$ transducer with gate cost }O({\bf M}(n)+\tilde{\textbf{Q}}_{2^{n+4}}+\log D)$$
This result is stated formally in  \Cref{thm:qfttransducer}. 

Plugging in $\tilde{\bf Q}_{2^{n+4}}=O(\frac{n}{\log n}{\bf M}(\log n))$ from~\cite{kayal2026QFTFromMultiplication}, our first QFT result becomes $O({\bf M}(n)+\frac{n}{\log n}{\bf M}(\log n)+\log D)=O({\bf M}(n)+\log D)$. 
If we think about an exact QFT transducer as being a replacement for an exact QFT circuit, we should compare the complexity of our transducer with that of the best known exact ${\sf QFT}_q$ circuits, denoted ${\bf Q}_q$ (or those with inverse poly$(q)$ error). Comparing QFT Result~1 with \Cref{eq:MZ-intro}, the complexity of our transducer replaces the dependence on ${\bf Q}_{2^{n+O(1)}}$, the exact complexity for powers of 2, with $\tilde{\bf Q}_{2^{n+4}}$, the approximate complexity, which we expect to be smaller. However, in both cases, the ${\bf M}(n)$ term dominates, and we get no improvement. We nonetheless describe the construction, in \Cref{sec:warm-up}, for two reasons: it is a useful warm-up for our second QFT transducer, and moreover, it is possible that the construction of Kitaev could be improved to avoid the ${\bf M}(n)$ term, which would improve our result correspondingly.

Our second exact transducer for $\QFT_q$ is based on our main result, stated informally in \Cref{thm:main-informal-queries,thm:main-informal}. Fourier states can be efficiently copied with $O(n)$ gates, so our main result turns any approximate unitary circuit for $\QFT_q$ into an exact transducer. This transducer has transduction complexity (see \Cref{sec:prelim}) $O(1)$ and costs $O(\tilde{\textbf Q}_q+\log D)$ gates, where again, $D$ is a truncation parameter, and we can reasonably expect $\log D = O(n)$. In fact, we can even make a milder assumption on the approximate Fourier transform we use, and replace $\tilde{\bf Q}_q$, which is the number of gates needed to approximate ${\sf QFT}_q$ in operator norm, with $\tilde{\bf Q}_q'$, defined as the number of gates needed to implement a unitary that maps each basis state $\ket{a}$, for $a<q$, to a state whose squared overlap with $\QFT_q\ket{a}$ is bounded above $\frac12$ by a constant (see \Cref{sec:application}). This is a weaker requirement -- it only concerns basis states, and it ignores the phase of each output state -- and so $\tilde{\bf Q}'_q$ might be smaller than $\tilde{\bf Q}_q$ (and is never larger). For easier comparison, we state the result, in this introduction, in terms of $\tilde{\bf Q}_q$.
$$\text{{\bf QFT Result 2:} an exact ${\sf QFT}_q$ transducer with gate cost }O(\tilde{\textbf{Q}}_{q}+\log D)$$
This second $\QFT_q$ result is stated formally in \Cref{cor:qft-generic}.

QFT Result 2 is {at least as good as} QFT Result 1 for $q$ a power of 2. For powers of 2, plugging in $\tilde{\bf Q}_{2^n}=O(\frac{n}{\log n}{\bf M}(\log n))$ from~\cite{kayal2026QFTFromMultiplication}, QFT Result 2 becomes $O(\frac{n}{\log n}{\bf M}(\log n)+\log D)$. Comparing this to the best known exact complexity, ${\bf Q}_{2^n}=O({\bf M}(n))$, our transducer has better complexity as long as ${\bf M}(\log n)/\log n=o({\bf M}(n)/n)$, for example if ${\bf M}(n)=\Omega(n\log^c n)$ for some constant $c>0$. 
If we plug in the $O(n)$ result claimed in~\cite{ailinearqftapprox}, our QFT Result 2 improves to $O(n+\log D)$, though we stress that the non-unitary result of~\cite{mele2026LinearQFT} is not sufficient for our purposes, and the unitary construction is as yet unverified. For arbitrary $q$, the best approximate and exact constructions both currently stand at $O({\bf M}(n))$, but if a better approximate construction were given, we would immediately see an improvement in our transducer.

\subsection{Discussion}

We give two sets of assumptions under which an approximate implementation of a
unitary $U$ can be turned into an exact transducer. In \Cref{sec:warm-up}, we assume an
exact preparation circuit specifically for $\QFT_q$ that maps $\ket{a}\ket{0}\mapsto\ket{a}\ket{\psi_{q,a}}$ and a bounded-error readout
that prepares $a$ from $\ket{\psi_{q,a}}$ with high probability. In \Cref{thm:main}, we assume a general approximation $\tilde U$ and
the ability to copy the states $\ket{\psi_a}$. In both cases, one of the assumed operations
depends on the phases of the states $\ket{\psi_a}$. The exact preparation circuit prepares these states,
and ${\sf UCOPY}$ does not copy $e^{i\theta}\ket{\psi_a}$ unless $e^{i\theta}=1$. A bounded-error
readout does not depend on these phases, since the same readout still works if every
$\ket{\psi_a}$ is multiplied by a phase. So $\tilde U$ and a bounded-error readout do not
distinguish $U$ from $UD$, where $D$ is a diagonal unitary, and from them one can at best
obtain a transducer for $UD$ for some $D$. In general, under what conditions can we purify an approximate implementation of a unitary? We believe this question merits further study.

QFT Result 2 might be strictly better than QFT Result 1, since the cost of QFT Result 1 contains the term ${\bf M}(n)$, whereas QFT Result 2 benefits directly from any new approximation of $\QFT_q$ that can be implemented with $o({\bf M}(n))$ gates. In this work, we have bounded the cost of every multiplication by ${\bf M}(n)$, but not all of these multiplications are equally hard. Kitaev's method, and hence QFT Result 1 and the exact construction of~\cite{mosca2003exactquantumfouriertransforms}, multiplies the contents of two registers, in order to apply the phases $\omega_q^{ab}$ (see \Cref{rem:phprod}), and it also multiplies by the known constant $q$. The latter is never more expensive than a general multiplication, and for some $q$ it can be cheaper. A new method of multiplying two registers into the phase that is cheaper than multiplication would potentially improve the complexity of Kitaev's method, and therefore our QFT Result 1.

\subsection{Note on AI use}
LLMs were used to assist with the proofs and figures, and to improve the writing of this paper. All AI-generated content has been checked carefully and rewritten as needed, and the authors take full responsibility for the correctness and presentation of the paper.

\subsection{Organization}

In \Cref{sec:prelim} we give preliminaries on transducers that are necessary for our results. In \Cref{sec:warm-up}, we first give a simple way to purify an approximate QFT due to Kitaev. This may serve as a useful warm-up, but it is not necessary for understanding the main results, which are in \Cref{sec:generic}. There we prove our main theorem, and apply it to get a better transducer for the QFT.

\section{Transducers Preliminaries}\label{sec:prelim}

In this section, we review the transducer model, first introduced in~\cite{belovs2024transducers}. The precise definition of a transducer is actually not needed to understand this paper, but we give it here for completeness. A transducer is a unitary $S$ acting on a direct sum of spaces, ${\cal H}\oplus {\cal L}$, where ${\cal H}$ is called the \emph{public space} and ${\cal L}$ is called the \emph{private space}. By \cite[Theorem~3.1]{belovs2024transducers}, whenever ${\cal H}\oplus{\cal L}$ is finite-dimensional, there is a unitary $U_S$ on ${\cal H}$ such that for any $\ket{\xi}\in{\cal H}$, there exists a vector $\ket{v}\in {\cal L}$, called a \emph{catalyst} such that
$$S(\ket{\xi}+\ket{v})=U_S\ket{\xi}+\ket{v}.$$
Informally, we say $S$ is \emph{a transducer for $U_S$}, or more formally we call $U_S$ the \emph{transduction action} of $S$, and write 
$$S:\ket{\xi}\rightsquigarrow U_S\ket{\xi}.$$
The squared norm of the catalyst is not necessarily 1, and is an important parameter. In particular, define the \emph{transduction complexity} of $S$ with respect to a vector $\ket{\xi}\in {\cal H}$, denoted $W(S,\ket{\xi})$, as the squared norm of the smallest possible catalyst for $\ket{\xi}$. Note that this is well defined whether or not $\ket{\xi}$ is a unit vector. Then for a subspace ${\cal H}_{\text{adm}}\subseteq{\cal H}$ of \emph{{admissible}} inputs, we define $W(S,{\cal H}_{\text{adm}})$ as the maximum over all unit vectors $\ket{\xi}\in {\cal H}_{\text{adm}}$ of $W(S,\ket{\xi})$. When ${\cal H}_{\text{adm}}$ is clear from context, we let $W(S)=W(S,{\cal H}_{\text{adm}})$, and otherwise $W(S)=W(S,{\cal H})$, and we call $W(S)$ the \emph{transduction complexity of $S$}.
Then the following theorem begins to justify our interest in transducers.

\begin{theorem}[{\cite[Theorem~5.5]{belovs2024transducers}}]\label{thm:transduction-alg}
Let $\eps\in (0,1)$ be any constant. There exists an algorithm that uses $O(W(S)+1)$ calls to $S$ and $O(W(S)+1)$ additional one- and two-qubit gates; and on input $\ket{\xi}\in {\cal H}$, outputs a state $\ket{\tilde\tau}$ such that $\norm{U_S\ket{\xi}-\ket{\tilde\tau}}\leq \eps$. 
\end{theorem}

This theorem says that if you have a transducer $S$, for some unitary $U_S$ that you want to implement, you can indeed approximately implement $U_S$, using $O(W(S)+1)$ calls to $S$. So the total resources of this algorithm for $U_S$ are the product of $W(S)+1$, and the resources needed to implement $S$ itself. \cite{belovs2024transducers} gives an algorithm that uses $K$ controlled calls to $S$ and $O(K)$ other gates, and whose output is within $2\sqrt{W(S)/K}$ of $U_S\ket{\xi}$.  This is at most $\eps$ for a suitable $K=O(W(S)+1)$, since $\eps$ is a constant.

\begin{remark}\label{rem:public-check}
The algorithm of \Cref{thm:transduction-alg} also uses $O(W(S)+1)$ computations that check whether the state is in the public space or the private space. In~\cite{belovs2024transducers}, each such check costs $O(1)$ gates, because it is assumed that there is a ``privacy qubit'' indicating which of the public and private spaces a state is in. In our case, this check will always cost $O(\log N)$ gates, which never dominates the complexity of implementing $S$, and so we don't bother maintaining a privacy qubit.  
\end{remark}

\paragraph{Example: Trivial Transducer.} For any $U$ on ${\cal H}$, $S=U$ on ${\cal H}\oplus {\cal L}$, where ${\cal L}=\{0\}$, is a transducer for $U$, since, for any $\ket{\xi}\in {\cal H}$:
$$S(\ket{\xi}+0)=U\ket{\xi}+0.$$
Since 0 is a catalyst for any $\ket{\xi}$, we have $W(S)=0$, even when all states in ${\cal H}$ are admissible. Thus, \Cref{thm:transduction-alg} says that we can implement $U$ using $O(1)$ calls to $U$, which is not the slightest bit surprising.

\paragraph{Example: Grover.} Let $S=(2\ket{\pi}\bra{\pi}-I)(I-2\Pi_M)$ be a Grover iterate, where $\ket{\pi}$ is the initial state and $M$ is the marked space. We will not prove the details, but $S$, with public space $\mathrm{span}\{\ket{\pi}\}$, is a transducer for the action 
$$\ket{\pi}\mapsto\left\{\begin{array}{ll}
\ket{\pi} & \mbox{if }\Pi_M\ket{\pi}=0\\
-\ket{\pi} & \mbox{else.}
\end{array}\right.$$
It can be shown that the transduction complexity is:
$$W(S)=\left\{\begin{array}{ll}
0 & \mbox{if }\Pi_M\ket{\pi}=0\\
\frac{1-\eps}{\eps} & \mbox{else,}
\end{array}\right.$$
where $\eps=\norm{\Pi_M\ket{\pi}}^2$. This suggests that we would need to run $S$ $O(1/\eps)$ times in order to distinguish the two cases, but the Grover iterate can be modified slightly so that $W(S)$ becomes $O(1/\sqrt{\eps})$ in both cases. 

\subsection{Transducer Composition}

In this section, we discuss how transducers can be modified and combined. The first fact we will use is easily verified.
\begin{claim}\label{claim:tensor}
    If $S$ is a transducer on ${\cal H}\oplus {\cal L}$ with transduction action $U_S$ and admissible states ${\cal H}_{\rm adm}$, then for any space ${\cal X}$, $S\otimes I_{\cal X}$ is a transducer on $({\cal H}\otimes {\cal X})\oplus ({\cal L}\otimes{\cal X})$ with transduction action $U_S\otimes I_{\cal X}$ and admissible states ${\cal H}_{\rm adm}\otimes {\cal X}$, and $W(S\otimes I_{\cal X})=W(S)$.
\end{claim}

The second fact is also easily verified, or see \cite[Proposition~9.1]{belovs2024transducers}.
\begin{claim}\label{claim:inverse}
    If $S$ is a transducer with transduction action $U_S$ on admissible states ${\cal H}_{\rm adm}$, then $S^\dagger$, with the same public and private spaces as $S$, and admissible states $U_S({\cal H}_{\rm adm})$, is a transducer with transduction action $U_S^\dagger$, and $W(S)=W(S^\dagger)$. 
\end{claim}

Given multiple transducers, we can compose them sequentially~\cite[Proposition~9.9]{belovs2024transducers}. We state two {versions of this result that are} convenient for our purposes, and include their proofs for completeness. We start with the special case where we want to compose a transducer with a plain unitary, which is trivially also a transducer.

\begin{lemma}[Sequential Composition with a Unitary]\label{rem:public}
    Let $S_1$ be a transducer on ${\cal H}\oplus {\cal L}$ with transduction action $U_1$ and admissible states ${\cal H}_{\rm adm}$. Let $U_2$ be a unitary on ${\cal H}{\oplus} {\cal L}$ that acts as the identity on ${\cal L}$. Let $S'=U_2S_1$ be the transducer on ${\cal H}\oplus {\cal L}$ with admissible states ${\cal H}_{\rm adm}$. Then $S'$ has transduction action $U_2U_1$ and $W(S')\leq W(S_1)$. Similarly, let $S''=S_1U_2$ be the transducer on ${\cal H}\oplus {\cal L}$ with admissible states $U_2^\dagger({\cal H}_{\rm adm})$. Then $S''$ has transduction action $U_1U_2$ and $W({S''})\leq W(S_1)$.
\end{lemma}
\begin{proof}
    Let $\ket{\xi}\in {\cal H}_{\rm adm}$, and let $\ket{v}$ be a catalyst for $\ket{\xi}$ for $S_1$, so $S_1(\ket{\xi}+\ket{v})=U_1\ket{\xi}+\ket{v}$, with $\norm{\ket{v}}^2\leq W(S_1)$. 
    \begin{align*}
        \ket{\xi}+\ket{v} &\overset{S_1}{\longmapsto} U_1\ket{\xi}+\ket{v}\\
        &\overset{U_2}{\longmapsto} U_2U_1\ket{\xi}+U_2\ket{v} = U_2U_1\ket{\xi}+\ket{v}.
    \end{align*}
    This proves $S'=U_2S_1$ has the claimed transduction action, and we can upper bound its transduction complexity by using $\norm{\ket{v}}^2\leq W(S_1)$. The $S''$ part of the lemma is proven almost identically.   \end{proof}

Next, we state the more general version, for sequentially composing two transducers.

\begin{lemma}[Sequential Composition]{\label{thm:seq-composition}}
    Let $S_1$ and $S_2$ be transducers on ${\cal H}\oplus {\cal L}$, with transduction actions $U_1$ and $U_2$ respectively, and admissible states ${\cal H}_{1,{\rm adm}}$ and ${\cal H}_{2,{\rm adm}}$. There is a transducer $S$ on $({\cal H}\oplus {\cal L})\otimes {\cal T}$, where ${\cal T}$ is a single-qubit register such that:
    \begin{enumerate}
        \item it has public space ${\cal H}\otimes\mathrm{span}\{\ket{0}_{\cal T}\}$, and admissible states $({\cal H}_{1,{\rm adm}}\cap U_1^\dagger({\cal H}_{2,{\rm adm}}))\otimes\mathrm{span}\{\ket{0}_{\cal T}\}$;
        \item it has transduction action $U_2U_1$ with transduction complexity $W(S)\leq W(S_1)+W(S_2)$;
        \item $S$ uses one controlled call to each of $S_1$ and $S_2$, {two controls} on being in ${\cal H}$, and $O(1)$ additional gates.
    \end{enumerate}
\end{lemma}
\begin{proof}
    We describe $S$ by its implementation, as follows:
    \begin{enumerate}
        \item Controlled on ${\cal T}$ being 0, apply $S_1$.
        \item Controlled on being in ${\cal H}$, apply ${\sf X}$ to ${\cal T}$.
        \item Controlled on ${\cal T}$ being 1, apply $S_2$.
        \item Controlled on being in ${\cal H}$, apply ${\sf X}$ to ${\cal T}$.
    \end{enumerate}
Let $\ket{\xi}\in {\cal H}_{1,{\rm adm}}\cap U_1^\dagger({\cal H}_{2,{\rm adm}})$. Let $\ket{v_1}$ be a catalyst for $\ket{\xi}$ for $S_1$ with $\norm{\ket{v_1}}^2\leq W(S_1)$; and let $\ket{v_2}$ be a catalyst for $U_1\ket{\xi}$, which is in ${\cal H}_{2,{\rm adm}}$ since $\ket{\xi}\in U_1^\dagger({\cal H}_{2,{\rm adm}})$, for $S_2$, with $\norm{\ket{v_2}}^2\leq W(S_2)$. 
    \begin{align*}
        \ket{\xi}\ket{0}+\ket{v_1}\ket{0}+\ket{v_2}\ket{1} &\overset{cS_1}{\longmapsto} S_1(\ket{\xi}+\ket{v_1})\ket{0}+\ket{v_2}\ket{1}\\
        &= (U_1\ket{\xi}+\ket{v_1})\ket{0}+\ket{v_2}\ket{1}\\
        &\overset{\sf cX}{\longmapsto} U_1\ket{\xi}\ket{1}+\ket{v_1}\ket{0}+\ket{v_2}\ket{1}\\
        &\overset{cS_2}{\longmapsto} S_2({U_1}\ket{\xi}+\ket{v_2})\ket{1}+\ket{v_1}\ket{0}\\
        &= U_2U_1\ket{\xi}\ket{1}+\ket{v_2}\ket{1}+\ket{v_1}\ket{0}\\
        &\overset{\sf cX}{\longmapsto} U_2U_1\ket{\xi}\ket{0}+\ket{v_2}\ket{1}+\ket{v_1}\ket{0}.
    \end{align*}
This proves $S$ has the claimed transduction action, and we can upper bound its transduction complexity by noting:
\begin{equation*}
    {\norm{\ket{v_1}\ket{0}+\ket{v_2}\ket{1}}^2} = \norm{\ket{v_1}}^2+\norm{\ket{v_2}}^2\leq W(S_1)+W(S_2).\qedhere
\end{equation*}
\end{proof}

It will sometimes be convenient to restrict the public space of a transducer to some subspace, which we can do by the following easily verified claim.

\begin{claim}[Restricting the public space]\label{rem:restrict}
Let $S$ be a transducer on ${\cal H}\oplus {\cal L}$ with transduction action $U_S$, and admissible states ${\cal H}_{\rm adm}\subseteq {\cal H}$. Let ${\cal H}'$ be a subspace of ${\cal H}$ containing both ${\cal H}_{\rm adm}$ and $U_S({\cal H}_{\rm adm})$. Then restricting the public space of $S$ to be the subspace ${\cal H}'$ does not change the transduction action or increase $W(S)$.
\end{claim}

Finally, we briefly mention \emph{functional composition} of transducers. A transducer $S$ may be implemented with an oracle $O$, which represents a certain unitary action. Then the specific transduction action of $S=S(O)$ also depends on $O$: $U_S(O)$. If $S'$ is a transducer whose transduction action is equal to $O$, then $S(S')$ will have transduction action $U_S(O)$. This is discussed in detail in~\cite{belovs2024transducers}, but we will make use of the following simple case. 

\begin{lemma}[Functional Composition]\label{lem:functional}
Let $S(O)$ be a transducer on ${\cal H}\oplus{\cal L}={\cal O}\otimes{\cal X}$ with public space ${\cal H}$, that makes $c=O(1)$ calls to a unitary $O$ on ${\cal O}$, each possibly controlled on ${\cal X}$, and $O(T)$ other operations. Let $S'$ be a transducer on ${\cal O}\otimes {\cal K}$ with public space ${\cal O}\otimes\mathrm{span}\{\ket{0}_{\cal K}\}$ and transduction action $O$. Then there is a transducer $S(S')$, acting on
${\cal O}\otimes{\cal X}\otimes{\cal K}\otimes {\cal J}$ where ${\cal J}=\mathrm{span}\{\ket{0},\dots,\ket{c}\}$,
such that:
\begin{enumerate}
\item $S(S')$ has public space ${\cal H}\otimes \mathrm{span}\{\ket{0}_{\cal KJ}\}$;
\item the transduction action of $S(S')$ is $U_S(O)$, and its transduction complexity is $W(S(S'))\leq W(S)+c\,W(S')(1+W(S))$;
\item $S(S')$ uses $c$ (controlled) calls to $S'$, $O(1)$ controls on ${\cal K}$ being $\ket{0}$, and $O(T)$ other (controlled) operations.
\end{enumerate}
\end{lemma}
\begin{proof}
Write $S(O)=U_cO_cU_{c-1}\cdots O_1U_0$, where $O_i$ is the $i$-th query, applied to ${\cal O}$, controlled, without loss of generality, on the first qubit of ${\cal X}$. We define $S(S')$ on ${\cal O}\otimes{\cal X}\otimes{\cal K}\otimes{\cal J}$ by replacing each $U_i$ with $U_i$ controlled on ${\cal J}$ being $\ket{0}$, denoted $cU_i$, and each $O_i$ with $P_iS'_iP_i$, where $P_i$ swaps $\ket{0}_{\cal J}$ and $\ket{i}_{\cal J}$ controlled on ${\cal K}$ being $\ket{0}$, and $S'_i$ applies $S'$ to ${\cal O}\otimes{\cal K}$ controlled on the first qubit of ${\cal X}$ being $\ket{1}$ and ${\cal J}$ being $\ket{i}$. This establishes item~3.

Let $\ket{\xi}_{\cal OX}\in {\cal H}$ be a unit vector, and let $\ket{\psi_0}=\ket{\xi}+\ket{v} \in {\cal O}\otimes{\cal X}$, where $\ket{v}\in {\cal L}$ is a catalyst for $S(O)$ for the state $\ket{\xi}$, so $S(O)(\ket{\xi}+\ket{v})=U_S(O)\ket{\xi}+\ket{v}$, and we can assume $\norm{\ket{v}}^2\leq W(S)$. 
Define for all $i\in\{0,\dots,c\}$, $\ket{\psi_i'}=U_i\ket{\psi_i}$, and for all $i\in\{1,\dots,c\}$, $\ket{\psi_i}=cO\ket{\psi_{i-1}'}$, where $cO$ is $O$ controlled on the first qubit of ${\cal X}$.  For each $i\in \{1,\dots,c\}$, let $\ket{v_i'}_{\cal OXK}$ be a catalyst for $S'$ for the state $\ket{\psi_{i-1}'}_{\cal OX}\ket{0}_{\cal K}$, which is in the public space of $S'$. Then $\ket{v_i'}$ is in the private space of $S'$, so it has no support on $\ket{0}_{\cal K}$; $S'(\ket{\psi_{i-1}'}\ket{0}+\ket{v_i'})=O\ket{\psi_{i-1}'}\ket{0}+\ket{v_i'}$; and we can assume that 
$$\norm{\ket{v_i'}}^2\leq \norm{\ket{\psi_{i-1}'}}^2W(S')=(1+\norm{\ket{v}}^2)W(S')\leq (1+W(S))W(S').$$
Define:
$$\ket{v'}=\sum_{i=1}^c\ket{v_i'}_{\cal OXK}\ket{i}_{\cal J}.$$
We first have that, for any $i\in\{0,\dots,c\}$, 
\begin{equation}\label{eq:func-1}
    cU_i(\ket{\psi_i}_{\cal OX}\ket{0}_{\cal KJ}+\ket{v'}_{\cal OXKJ})=U_i\ket{\psi_i}_{\cal OX}\ket{0}_{\cal KJ}+\ket{v'}_{\cal OXKJ}=
    \ket{\psi_i'}_{\cal OX}\ket{0}_{\cal KJ}+\ket{v'}_{\cal OXKJ},
\end{equation}
which follows from the fact that $cU_i$ applies $U_i$ controlled on $\ket{0}_{\cal J}$, and $\ket{v'}$ has no support on $\ket{0}_{\cal J}$. We next have that, for all $i\in \{1,\dots,c\}$,
\begin{align*}
    \ket{\psi_{i-1}'}_{\cal OX}\ket{0}_{\cal KJ}+\ket{v'}_{\cal OXKJ} &\overset{P_i}{\mapsto}
    \ket{\psi_{i-1}'}_{\cal OX}\ket{0}_{\cal K}\ket{i}_{\cal J}+\ket{v'}_{\cal OXKJ},
\end{align*}
since $P_i$ is controlled on $\ket{0}_{\cal K}$, on which $\ket{v'}$ has no support, since each $\ket{v_i'}$ has no support on it. Next, since $S_i'$ only applies to the $\ket{i}_{\cal J}$ part, this maps to:
\begin{align*}
    &\overset{S_i'}{\mapsto}
    S_i'(\ket{\psi_{i-1}'}_{\cal OX}\ket{0}_{\cal K}+\ket{v_i'}_{\cal OXK})\ket{i}_{\cal J}+\sum_{i'\neq i}\ket{v_{i'}'}\ket{i'}\\
    &=(cO\ket{\psi_{i-1}'}_{\cal OX}\ket{0}_{\cal K}+\ket{v_i'}_{\cal OXK})\ket{i}_{\cal J}+\sum_{i'\neq i}\ket{v_{i'}'}\ket{i'}
    =\ket{\psi_i}_{\cal OX}\ket{0}_{\cal K}\ket{i}_{\cal J}+\ket{v'}.
\end{align*}
Then applying $P_i$ again maps $\ket{i}_{\cal J}$ to $\ket{0}_{\cal J}$ in the first term, and fixes the second term, so that
\begin{equation}\label{eq:func-2}
    P_iS_i'P_i(\ket{\psi_{i-1}'}_{\cal OX}\ket{0}_{\cal KJ}+\ket{v'}_{\cal OXKJ})=
    \ket{\psi_i}_{\cal OX}\ket{0}_{\cal KJ}+\ket{v'}_{\cal OXKJ}.
\end{equation}
Combining \Cref{eq:func-1} and \Cref{eq:func-2}, we have
$$S(S')(\ket{\xi}_{\cal OX}\ket{0}_{\cal KJ}+\ket{v}_{\cal OX}\ket{0}_{\cal KJ}+\ket{v'}) = S(O)(\ket{\xi}\ket{0}+\ket{v}\ket{0})+\ket{v'}=U_S(O)\ket{\xi}\ket{0}+\ket{v}\ket{0}+\ket{v'}.$$
To complete the proof, we upper bound the transduction complexity by observing 
$$\norm{\ket{v}\ket{0}+\ket{v'}}^2=\norm{\ket{v}}^2+\sum_{i=1}^c\norm{\ket{v_i'}}^2\leq W(S)+c(1+W(S))W(S'),$$
as claimed.
\end{proof}

In some cases, the above result can be improved upon, such as when the controlled calls to $O$ are only ever applied to states with only a small amplitude on the control being set, but for our purposes, the above is sufficient.

\subsection{Infinite counters and truncation}\label{sec:truncation}

To get exact transducers, we will make use of an explicit construction of an exact transducer for amplitude amplification (see \Cref{sec:amp-amp}) and \emph{purification} (see \Cref{sec:purifiers}). However, these exact transducers make use of an infinite-dimensional register, which is not realistic. In particular, in each of these transducers, part of the implementation of the transducer is to increment this infinite register, which would require infinitely many gates in any standard gate model. Thus, in practice, we need to truncate these transducers to finite dimensions in order to make use of them. We compose the exact, infinite-dimensional transducers first, and truncate only the final transducer. By \Cref{lem:exact-truncation} below, the truncated transducer behaves exactly like the infinite one in the algorithm of \Cref{thm:transduction-alg}, as long as the counters are truncated at a large enough value compared to the number of iterations.

\paragraph{Infinite-dimensional transducers.} In infinite dimensions, a catalyst need not exist for every $\ket{\xi}\in{\cal H}$. For a unitary $S$ on ${\cal H}\oplus{\cal L}$ with ${\cal L}$ infinite-dimensional, we say that $S$ transduces $\ket{\xi}$ into $\ket{\tau}$ with catalyst $\ket{v}\in{\cal L}$ if $\norm{\ket{v}}<\infty$ and $S(\ket{\xi}+\ket{v})=\ket{\tau}+\ket{v}$. 
An infinite-dimensional $S$ cannot be implemented, though, without first truncating it, which is what the rest of this section is about.

\paragraph{Counters.} The only infinite-dimensional registers we use are \emph{counters}. A counter is a register ${\cal C}$ with orthonormal basis $\{\ket{\ell}:\ell\in\ZZ\}$, such that the only allowed operations on a counter are:
\begin{description}
    \item[Counter steps:] increment, ${\sf Inc}:\ket{\ell}\mapsto \ket{\ell+1}$, and decrement, ${\sf Inc}^\dagger$, possibly controlled on a finite register;
    \item[Counter controls:] an operation on a finite register controlled on $\ell\in [A,B]$ for fixed integers $A\leq B$.
\end{description}
As in \cite[Section~3.2]{belovs2024purifier}, we let counters range over $\ZZ$, so that the increment and decrement are unitary. We can think of a counter as a placeholder for a finite-dimensional register, $\mathrm{span}\{\ket{-D},\dots,\ket{D}\}$, whose dimension $2D+1$ will be computed at some later time. Once we fix $D$, the counter steps, increment and decrement, must be replaced with mod $2D+1$ operations, and it is clear that these operations, as well as the counter controls, will have gate complexity $O(\log D)$. In fact, controlling on the counter being 0, which is one type of counter control, can be made to have gate complexity $O(1)$ as follows. Maintain a counter flag, and every time the counter is incremented or decremented, first flip the flag if the counter is zero, then increment/decrement, then flip the flag if the counter is 0. This does not change the asymptotic cost of increment and decrement, but it ensures we can check if the counter is 0 by simply checking the flag. This is useful because we will generally have the counter being 0 a condition of being in the public space, and we want checking if we're in the public space to be cheap (see \Cref{rem:public-check}). 

The reason we hold off fixing $D$ is that, as long as $D$ is infinite, the transducer is exact, and it composes with other transducers exactly. When a transducer is eventually run, via \Cref{thm:transduction-alg}, we will soon see that if we choose the dimension $D$ sufficiently large, it cuts off a part of the space that would never be reached anyway, and so there is no additional error introduced by this truncation. 

\paragraph{Exact truncation.} To make the above claim rigorous, we use the notion of \emph{exact truncation} from \cite[Section~2.3]{jeffery2026groundStateEnergy}. There, the private space is ${\cal L}=\mathrm{span}\{\ket{\ell}_{\cal C}:\ell\in\mathbb{N}_0\}\otimes{\cal V}$ for a finite-dimensional ${\cal V}$, $\ell$ is called the \emph{level}, and ${\cal L}_{\leq D}\defeq\mathrm{span}\{\ket{\ell}_{\cal C}:\ell\leq D\}\otimes{\cal V}$. In our setting, a transducer acts on a finite-dimensional register ${\cal V}$ and counters ${\cal C}_1,\dots,{\cal C}_r$ over $\ZZ$, and we only truncate transducers whose public space ${\cal H}$ is spanned by computational basis states in which all counters are $\ket{0}$; this holds for \Cref{thm:qfttransducer,thm:main}. We define the \emph{level} of a computational basis state as $\max_i|\ell_i|$, where $\ell_i$ is the value of ${\cal C}_i$, and let ${\cal L}_{\leq D}$ be the span of the basis states of ${\cal L}={\cal H}^\perp$ of level at most $D$. So ${\cal H}\oplus{\cal L}_{\leq D}$ is the span of all basis states of level at most $D$; these spaces are nested and finite-dimensional, and ${\cal H}$ has level $0$.

\begin{definition}[{\cite[Definition~2.8]{jeffery2026groundStateEnergy}}]\label{def:exact-truncation}
Let $D\geq 1$ and $m\geq 0$ be integers. A unitary $S^{[D]}$ on ${\cal H}\oplus{\cal L}_{\leq D}$ is an \emph{exact $(D,m)$-truncation} of a unitary $S$ on ${\cal H}\oplus{\cal L}$ if
\begin{enumerate}
\item $S$ maps ${\cal H}\oplus{\cal L}_{\leq\ell}$ into ${\cal H}\oplus{\cal L}_{\leq\ell+m}$ for all $\ell<D-m$; and
\item $S^{[D]}$ equals $S$ when restricted to ${\cal H}\oplus{\cal L}_{\leq D-m}$.
\end{enumerate}
\end{definition}

If we start with a state in the public space, which is level 0, and each application of $S$ increases the level by at most $m$, after $K$ calls to $S$, we have not gone beyond level $Km$, and so replacing $S$ with $S^{[D]}$ for $D>Km$ will make \emph{no} difference, leading to the following result:

\begin{lemma}[{\cite[Lemma~2.9]{jeffery2026groundStateEnergy}}]\label{lem:exact-truncation}
Let $S^{[D]}$ be an exact $(D,m)$-truncation of $S$, and let $K<D/m$. Then the algorithms of \Cref{thm:transduction-alg} with $K$ calls to $S$ and with $K$ calls to $S^{[D]}$ act identically on every $\ket{\xi}\in{\cal H}$.
\end{lemma}

As described above, counters have a natural truncation $S^{[D]}$, which is the one where we replace each counter with $\mathrm{span}\{\ket{\ell}:-D\leq \ell\leq D\}$, and each ${\sf Inc}$ and ${\sf Inc}^\dagger$ with their modulo $2D+1$ versions. For this truncation (the only kind of truncation we will consider in this work), we have the following. 

\begin{claim}\label{claim:truncation}
    Suppose that for every $\ell$, when $S$ is applied to a state in ${\cal H}\oplus{\cal L}_{\leq\ell}$, the state is supported on levels at most $\ell+m$ at every point during the application. This holds in particular if one application of $S$ applies at most $m$ counter steps. Then $S^{[D]}$ is an exact $(D,m)$-truncation of~$S$.
\end{claim}
\begin{proof}
    {If one application of $S$ applies at most $m$ increments and decrements to each counter, then every counter value changes by at most $m$, so the assumption holds. The assumption at the end of the application gives condition 1.} On states of level at most $D-m$, all counter values therefore stay in $\{-D,\dots,D\}$, so no increment or decrement wraps around modulo $2D+1$, which gives condition 2.
\end{proof}

We remark that it may be possible to get better results by truncating different counters at different levels, but since we have only a constant number of counters, there is no asymptotic benefit to doing so, and so we avoid the complication it would require.

\subsection{Transducer for amplitude amplification}\label{sec:amp-amp}

In the problem of amplitude amplification, we are given a state preparation unitary $A$ such that
$$A\ket{0}=\ket{\pi}$$
for some initial state $\ket{\pi}\in{\cal V}$, and a reflection
$$R=I-2\Pi_M$$
of a marked subspace $M$ of ${\cal V}$. Let $\mu\defeq \norm{\Pi_M\ket{\pi}}^2$, and suppose that $\mu>0$. We want to prepare the normalized marked state $\ket{\pi_M}=\Pi_M\ket{\pi}/\norm{\Pi_M\ket{\pi}}$. 

\begin{theorem}[\cite{jeffery2026groundStatePrep}]\label{thm:amp-amp}
    There exists a transducer $S_{\mathrm{AA}}(R)$ such that:
    \begin{enumerate}
        \item $S_{\mathrm{AA}}(R)$ acts on ${\cal F}\otimes{\cal C}\otimes{\cal V}\otimes{\cal G}$, where ${\cal F}$ and ${\cal G}$ are qubits and ${\cal C}$ is a counter, with public space
        ${\cal H}=\big(\mathrm{span}\{\ket{0}_{\cal F}\ket{0}_{\cal C}\}\otimes{\cal V}\oplus\mathrm{span}\{\ket{1}_{\cal F}\}\otimes{\cal C}\otimes{\cal V}\big)\otimes{\cal G}$,
        and admissible states ${\cal H}_{\mathrm{adm}}=\mathrm{span}\{\ket{0}_{\cal F}\ket{0}_{\cal C}\ket{\pi}_{\cal V}\ket{0}_{\cal G}\}$;
        \item it performs the following transduction exactly, with transduction complexity $O(1/\sqrt{\mu})$:
        $$\ket{0}_{\cal F}\ket{0}_{\cal C}\ket{\pi}_{\cal V}\ket{0}_{\cal G}\rightsquigarrow\ket{1}_{\cal F}\ket{\lambda}_{\cal C}\ket{\pi_M}_{\cal V}\ket{0}_{\cal G},$$
        where $\ket{\lambda}$ is a unit vector that depends only on $\mu$;
        \item $S_{\mathrm{AA}}(R)$ makes one controlled call to each of $A$ and $A^\dagger$ and $O(1)$ controlled calls to $R$; 1 counter step and $O(1)$ counter controls; and $O(\log\dim{\cal V})$ additional gates. None of the operations other than the calls to $A$, $A^\dagger$ and $R$ depend on $A$, $R$ or $\mu$.
    \end{enumerate}
\end{theorem}
Above, we treat the calls to $R$ as oracle calls, but not the calls to $A$, because in the setting where we will use this, implementing $A$ will be quite simple, whereas $R$ will be implemented by a transducer, and we will use transducer composition (see {\Cref{lem:functional}}) to instantiate it. 

\begin{proof}
Our proof is based on the amplitude amplification transducer of \cite{jeffery2026groundStatePrep}, which works for $\mu\leq\frac12$. We can always ensure this holds by making everything slightly less marked, and this is the purpose of the extra qubit $\cal G$. 
    Let $A'\defeq A\otimes {\sf H}_{\cal G}$, where ${\sf H}_{\cal G}$ is a {Hadamard gate} on $\cal G$, and $R'\defeq I-2\,\Pi_M\otimes\ketbra{1}{1}_{\cal G}$, which is $R$ controlled on ${\cal G}=\ket{1}$. Then $A'\ket{0}\ket{0}_{\cal G}=\ket{\pi'}$ for $\ket{\pi'}\defeq\ket{\pi}\ket{+}_{\cal G}$, and for the marked space $M'\defeq M\otimes\mathrm{span}\{\ket{1}_{\cal G}\}$ of ${\cal V}\otimes{\cal G}$, the state $\ket{\pi'}$ has marked weight $\mu/2\in(0,\frac12]$ and normalized marked state $\ket{\pi_M}\ket{1}_{\cal G}$. So \cite[Theorem~3.10]{jeffery2026groundStatePrep}, with the implementation of \cite[Section~3.4 and Theorem~3.19]{jeffery2026groundStatePrep}, applied to $A'$ and $R'$ on ${\cal V}\otimes{\cal G}$, gives a transducer $S'$ on ${\cal F}\otimes{\cal C}\otimes{\cal V}\otimes{\cal G}$ with public space ${\cal H}$ that performs
    $$\ket{0}_{\cal F}\ket{0}_{\cal C}\ket{\pi'}\rightsquigarrow\ket{1}_{\cal F}\ket{\lambda}_{\cal C}\ket{\pi_M}\ket{1}_{\cal G}$$
    exactly, with transduction complexity $O(1/\sqrt{\mu/2})=O(1/\sqrt{\mu})$, where $\ket{\lambda}$ depends only on $\mu/2$.

    Let $S_{\mathrm{AA}}(R)\defeq {\sf X}'_{\cal G}\,S'\,{\sf H}'_{\cal G}$, where ${\sf H}'_{\cal G}$ is ${\sf H}_{\cal G}$ controlled on ${\cal F}=\ket{0}$ and ${\cal C}=\ket{0}$, and ${\sf X}'_{\cal G}$ is ${\sf X}_{\cal G}$ controlled on ${\cal F}=\ket{1}$. Both are unitaries on ${\cal H}$ that act as the identity on the private space of $S'$, where ${\cal F}=\ket{0}$ and ${\cal C}\neq\ket{0}$. So by \Cref{rem:public}, $S_{\mathrm{AA}}(R)$ has the same transduction complexity as $S'$, and it performs
    \begin{equation*}\ket{0}\ket{0}\ket{\pi}\ket{0}_{\cal G}\;\overset{{\sf H}'_{\cal G}}{\longmapsto}\;\ket{0}\ket{0}\ket{\pi'}\;\rightsquigarrow\;\ket{1}\ket{\lambda}\ket{\pi_M}\ket{1}_{\cal G}\;\overset{{\sf X}'_{\cal G}}{\longmapsto}\;\ket{1}\ket{\lambda}\ket{\pi_M}\ket{0}_{\cal G}.\qedhere\end{equation*}

\end{proof}

\subsection{Purifiers}\label{sec:purifiers}

Imagine an oracle $O$ that acts on ${\cal Y}\otimes{\cal A}\otimes{\cal W}$, for some 2-dimensional \emph{answer} space ${\cal A}$, as:
\begin{equation}\label{eq:O-purifier}
O\ket{a}_{\cal Y}\ket{0}_{\cal A}\ket{0}_{\cal W}=\ket{a}_{\cal Y}\ket{\phi_a}_{\cal AW},\quad\mbox{where}\quad \ket{\phi_a}\defeq \sqrt{p_0(a)}\ket{0}_{\cal A}\ket{\phi_{a,0}}_{\cal W}+\sqrt{p_1(a)}\ket{1}_{\cal A}\ket{\phi_{a,1}}_{\cal W},
\end{equation}
for every {state $\ket{a}$ in a fixed orthonormal basis $B_{\cal Y}$ of ${\cal Y}$} (it need not be the computational basis), and we are promised that there exists some $\delta>0$ such that for every $a$, there is some $b(a)\in\{0,1\}$ such that $p_{b(a)}(a)\geq \frac{1}{2}+\delta$. The goal is to determine $b(a)$.

\begin{theorem}[\cite{belovs2024purifier}]\label{thm:purifier}
Let $O$ be as above.
There exists a transducer $S_{\mathrm{pur}}(O)$ such that
    \begin{enumerate}
        \item $S_{\mathrm{pur}}(O)$ acts on ${\cal Y}\otimes {\cal C}\otimes {\cal A}\otimes {\cal W}$ for {a counter ${\cal C}$}, with public space {${\cal H}={\cal Y}\otimes\mathrm{span}\{\ket{0}_{\cal C}\ket{0}_{\cal A}\ket{0}_{\cal W}\}$};
        \item it performs the following transduction {exactly, with} transduction complexity $O(1/\delta)$:
        $$\ket{a}\ket{0}\ket{0}\ket{0}\rightsquigarrow (-1)^{b(a)}\ket{a}\ket{0}\ket{0}\ket{0};$$
        \item $S_{\mathrm{pur}}(O)$ makes $O(1)$ controlled calls to each of $O$ and $O^\dagger$; $m_{\rm pur} \defeq 4$ counter steps and $O(1)$ counter controls; and $O(\log \dim {\cal W})$ additional gates.
    \end{enumerate}
\end{theorem}
\begin{proof}
This theorem follows from the construction in \cite{belovs2024purifier}, with the only differences from what's stated there being that in \cite{belovs2024purifier} there is no control register $\cal Y$, and the input oracle is a reflection around $\ket{\phi_a}=\ket{\phi}$. Both changes are simple extensions, which we now detail.
Let
$$O_{\rm ref}=\sum_a\ketbra{a}{a}_{\cal Y}\otimes O_{{\rm ref},a},\qquad\text{where }O_{{\rm ref},a}\defeq(2\ketbra{\phi_a}{\phi_a}-I)_{\cal AW},$$
and let $S'(O_{\rm ref})$ be the purifier of \cite[Theorem~3.7]{belovs2024purifier}, whose counter, answer qubit and workspace are our ${\cal C}$, ${\cal A}$ and ${\cal W}$. 
Only $O_{\rm ref}$ acts on ${\cal Y}$, so $S'(O_{\rm ref})=\sum_a\ketbra{a}{a}_{\cal Y}\otimes S'(O_{{\rm ref},a})$. By \cite[Theorem~3.7]{belovs2024purifier}, $S'(O_{{\rm ref},a})$ has transduction action:
$$\ket{\phi_a}_{\cal AW}\rightsquigarrow (-1)^{b(a)}\ket{\phi_a}_{\cal AW}.$$ 
By the promise, $|\frac12-p_1(a)|\geq\delta$, so by \cite[Theorem~3.7]{belovs2024purifier} there is a catalyst $\ket{v_a}$ with $\norm{\ket{v_a}}^2=O(1/\delta)$ and
$S'(\ket{a}\ket{0}_{\cal C}\ket{\phi_a}+\ket{a}\ket{v_a})=(-1)^{b(a)}\ket{a}\ket{0}_{\cal C}\ket{\phi_a}+\ket{a}\ket{v_a}$. Since $\ket{v_a}$ is a catalyst, it is in the private space of $S'(O_{{\rm ref},a})$, and so it is not supported on $\ket{0}$ in ${\cal C}$. 

Note that $O_{\rm ref}=O R_0 O^\dagger$, where $R_0$ reflects around states with $\ket{0}\ket{0}$ in ${\cal AW}$. 
Let\footnote{This is the state-generating purifier of \cite[Corollary~3.8]{belovs2024purifier}.} $S_{\rm pur}(O)\defeq(O^\dagger)^{\rm pub}S'(O_{\rm ref})\,O^{\rm pub}$, where ${}^{\rm pub}$ means controlled on ${\cal C}$ being $\ket{0}$, that is, on being in the public space {${\cal H}'\defeq{\cal Y}\otimes\mathrm{span}\{\ket{0}_{\cal C}\}\otimes{\cal A}\otimes{\cal W}$ of $S'(O_{\rm ref})$}. This can be implemented using $O(1)$ controlled calls to each of $O$ and $O^\dagger$, since $S'(O_{\rm ref})$ uses $O(1)$ controlled calls to $O_{\rm ref}$. Each of the $O(1)$ calls to $O_{\rm ref}$ additionally requires a reflection that costs $O(\log\dim{\cal W})$ gates.
The additional operations used by $S'(O_{\rm ref})$ (all on ${\cal AW}$) are: the $O(1)$ calls to $O_{\rm ref}$ are controlled on the value of ${\cal C}$; two controlled increments of ${\cal C}$; two controlled decrements of ${\cal C}$. These are the $m_{\rm pur}=4$ counter operations from item~3, and the $D$-level truncation (see \Cref{sec:truncation}) can be implemented using $O(\log D)$ additional gates. 

Since $\ket{a}\ket{v_a}$ has no support on ${\cal C}=0$,
\[
S_{\rm pur}(O)\big(\ket{a}\ket{0}\ket{0}\ket{0}+\ket{a}\ket{v_a}\big)=(-1)^{b(a)}\ket{a}\ket{0}\ket{0}\ket{0}+\ket{a}\ket{v_a}.
\]
For any $\sum_a\alpha_a\ket{a}\ket{0}\ket{0}\ket{0}\in{{\cal H}}$, the catalyst $\sum_a\alpha_a\ket{a}\ket{v_a}$ is in the private space of $S'(O_{\rm ref})$, yields the claimed transduction action by linearity, and has squared norm $O(1/\delta)$.{ So $S_{\rm pur}(O)$ is a transducer with public space ${\cal H}'$ that performs the claimed transduction on ${\cal H}\subseteq{\cal H}'$. Since the inputs and outputs lie in ${\cal H}$, by \Cref{rem:restrict} it is also a transducer with public space ${\cal H}$, with the same catalysts.}
\end{proof}

The purifier can be extended to the case of an oracle that computes an $n$-bit string into an output register with bounded error. Suppose $O$ acts on ${\cal Y}\otimes {\cal A}\otimes {\cal W}$, where now ${\cal A}$ is an $n$-qubit register, as:
\begin{equation}\label{eq:O-string-purifier}
O\ket{a}_{\cal Y}\ket{0}_{\cal A}\ket{0}_{\cal W}=\ket{a}_{\cal Y}\ket{\phi_a}_{\cal AW},\end{equation}
where we are promised that there exists $\delta>0$ such that for every $\ket{a}$ (again ranging over a fixed orthonormal basis $B_{\cal Y}$ of ${\cal Y}$), there is some $b(a)\in \{0,1\}^n$ such that
$$p_{b(a)}(a)\defeq \norm{(\ketbra{b(a)}{b(a)}_{\cal A}\otimes I_{\cal W})\ket{\phi_a}}^2\geq \frac{1}{2}+\delta.$$
The goal is to determine $b(a)$.

\begin{theorem}[\cite{belovs2024purifier}]\label{thm:string-purifier}
    Let $O$ be as above. There exists a transducer $S_{\mathrm{pur}}(O)$ such that
    \begin{enumerate}
        \item $S_{\mathrm{pur}}(O)$ acts on ${\cal Y}\otimes {\cal A}'\otimes {\cal C}\otimes {\cal A}\otimes {\cal W}\otimes{\cal B}$ for a counter ${\cal C}$, ${\cal A}'\equiv {\cal A}$ and ${\cal B}=\mathbb{C}^2$, with public space {${\cal H}={\cal Y}\otimes{\cal A}'\otimes \mathrm{span}\{\ket{0}_{\cal C}\ket{0}_{\cal A}\ket{0}_{\cal W}\ket{0}_{\cal B}\}$};
        \item for every $a$ and every $y\in\{0,1\}^n$, it performs the following transduction exactly, with transduction complexity $O(1/\delta)$:
        $$\ket{a}_{\cal Y}\ket{y}_{{\cal A}'}\ket{0}_{\cal C}\ket{0}_{\cal A}\ket{0}_{\cal W}\ket{0}_{\cal B}\rightsquigarrow \ket{a}_{\cal Y}\ket{y\oplus b(a)}_{{\cal A}'}\ket{0}_{\cal C}\ket{0}_{\cal A}\ket{0}_{\cal W}\ket{0}_{\cal B};$$
        \item $S_{\mathrm{pur}}(O)$ makes $O(1)$ controlled calls to each of $O$ and $O^\dagger$, and it acts on ${\cal C}$ in the same way as in \Cref{thm:purifier}. For every power of two $D$, its $D$-level truncation, which is an exact $(D, m_{\rm pur})$-truncation, uses $O(1)$ controlled calls to $O$ and $O^\dagger$ and $O(n+\log D+\log \dim {\cal W})$ additional gates.
    \end{enumerate}
\end{theorem}
This theorem follows from applying the same Bernstein-Vazirani reduction of \cite[Section~7]{belovs2024purifier} to our \Cref{thm:purifier}.

\section{Warm-up: Transducer for $\QFT_q$}\label{sec:warm-up}

As a warm-up, we first present Kitaev's approach to approximating ${\sf QFT}_q$ (\Cref{sec:kitaev}), and show how a part of his algorithm, which contains all the approximation error, can be purified (\Cref{sec:kitaev-transducer}) to get an exact transducer for ${\sf QFT}_q$ with the same complexity as Kitaev's approximate algorithm. We work in the standard quantum circuit model whose elementary gates are arbitrary single-qubit unitaries and the ${\sf CNOT}$ gate. In this section, we will explicitly embed each $q$-dimensional register into $n$ qubits for some $n\geq \log q$. We use the notation $\omega_q = e^{i2\pi/q}$. 
We start by introducing the operations used in Kitaev's method. 

\paragraph{Phase Product.} Let ${\sf PhProd}_q$ be the phase product unitary that acts as
\begin{equation}
{\sf PhProd}_q:\ket{a}\ket{b}\mapsto e^{2\pi i a b / q}\ket{a}\ket{b}.
\end{equation}
The phase product unitary ${\sf PhProd}_q$ can be implemented by first applying integer multiplication to a workspace register, mapping $\ket{a}\ket{b}\ket{0}\mapsto \ket{a}\ket{b}\ket{ab}$. Then for $s=0,\dots,n-1$, on qubit $s$ of $\ket{ab}$, apply the 1-qubit gate $\mathrm{diag}(1, \omega_q^{2^s})$, where $s=0$ indicates the least significant bit. Finally we undo the multiplication, resulting in the map $\ket{a}\ket{b}\ket{0}\mapsto \omega_q^{ab}\ket{a}\ket{b}\ket{0}$. This can be done using 2 multiplication steps with $O(n)$ ancilla qubits and $O(n)$ phase gates which totals $O({\bf M}(n))$ gates and $O(n)$ ancillas, where ${\bf M}(n)$ is the cost of multiplying two $n$-bit integers. The cost of swapping two $n$-qubit registers is $O(n)$ ${\sf CNOT}$ gates. 

\paragraph{Controlled Decrement.} Let $\Dec_q$ be the cyclic shift on $\mathbb{C}^q$, that is, the unitary that acts as $\Dec_q \ket{a} = \ket{a - 1 \bmod q}$ for $a < q$.  
We then define $\Dec_q$ to act as identity on all basis states $\ket{z}$ where $q \leq z < 2^n$. We note that the eigenbasis of $\Dec_q$ is $\{\ket{\psi_{q,a}}: 0 \leq a< q\} \cup \{\ket{z}:q\leq z< 2^n\}$, and that $\Dec_q\ket{\psi_{q,a}} = \omega_q^a\ket{\psi_{q,a}}$ for all $a\in\{0,\dots,q-1\}$. We now define the controlled decrement operator as
\begin{equation}\label{eq:CDec_q}
\CDec_q\ket{k}\ket{a}=
\begin{cases}
\ket{k}\ket{a-k\bmod q} & \text{if } a<q,\\
\ket{k}\ket{a} & \text{if } q\leq a<2^n.
\end{cases}
\end{equation}
We will use this unitary in a phase estimation algorithm, and as such we note that implementing $\CDec_q$ does not take repeated applications of $\Dec_q$, which in the standard phase estimation procedure from \cite{cleve1997QAlgsRevisited} would imply a number of calls to this unitary $\Dec_q$ that is exponential in $n$. Instead, we can use an adder construction (like the one in \cite{cuccaro2004newquantumripplecarryaddition}) and control it on $a$ being less than $q$ using $O(n)$ gates.

\paragraph{Uniform Superposition.}  We write $\Unif_q$ for an $n$-qubit unitary with 
$$\Unif_q\ket{0}=\ket{\psi_{q,0}}=\frac{1}{\sqrt{q}}\sum_{b=0}^{q-1}\ket{b}.$$
The state $\ket{\psi_{q,0}}$ can be prepared exactly with $O(n)$ gates, including single-qubit rotations whose angles depend on $q$, using the algorithm of \cite{shukla2024uniform}.

\subsection{Kitaev's method}\label{sec:kitaev}

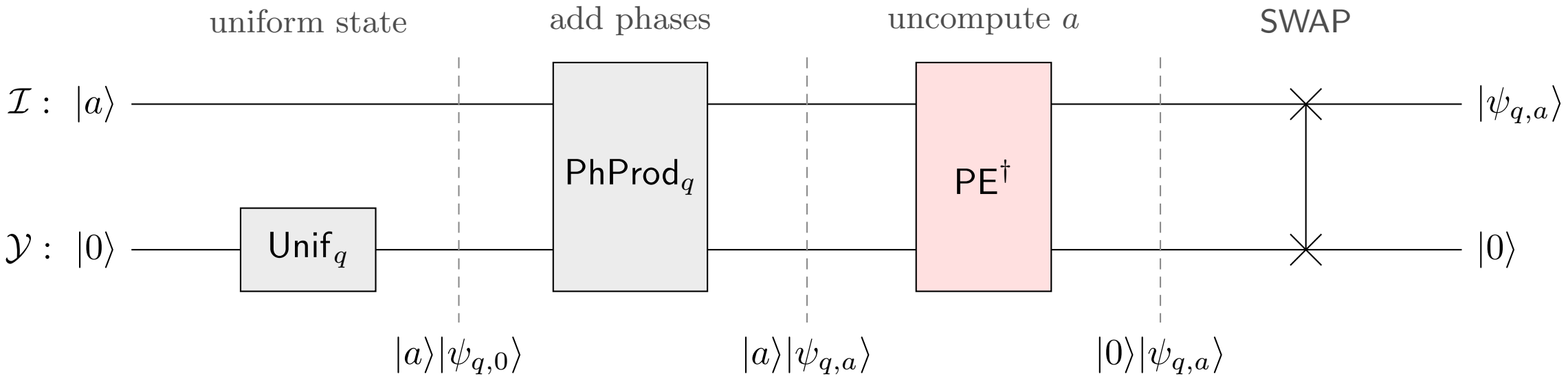
\begin{figure}[t]
\centering
\begin{tikzpicture}[
    font=\small,
    gate/.style={draw, fill=gray!15, align=center, inner sep=3pt, minimum height=0.8cm, minimum width=1.3cm},
    tall/.style={gate, minimum height=2.2cm},
    inexact/.style={fill=red!12},
    slice/.style={densely dashed, black!45},
    lab/.style={font=\footnotesize, text=black!70}
]
\draw (0,0) -- (12.8,0);
\draw (0,-1.4) -- (12.8,-1.4);
\node[left] at (0,0) {${\cal I}:\ \ket{a}$};
\node[left] at (0,-1.4) {${\cal Y}:\ \ket{0}$};
\node[gate] at (1.7,-1.4) {$\Unif_q$};
\node[tall] at (4.8,-0.7) {${\sf PhProd}_q$};
\node[tall, inexact] at (8.2,-0.7) {$\PE^\dagger$};
\draw (11.3,0) -- (11.3,-1.4);
\foreach \y in {0,-1.4} {
    \draw (11.15,\y-0.15) -- (11.45,\y+0.15);
    \draw (11.15,\y+0.15) -- (11.45,\y-0.15);
}
\node[right] at (12.8,0) {$\ket{\psi_{q,a}}$};
\node[right] at (12.8,-1.4) {$\ket{0}$};
\node[lab] at (1.7,0.8) {uniform state};
\node[lab] at (4.8,0.8) {add phases};
\node[lab] at (8.2,0.8) {uncompute $a$};
\node[lab] at (11.3,0.8) {$\SWAP$};
\foreach \x/\s in {3.15/{\ket{a}\ket{\psi_{q,0}}}, 6.5/{\ket{a}\ket{\psi_{q,a}}}, 9.9/{\ket{0}\ket{\psi_{q,a}}}} {
    \draw[slice] (\x,0.45) -- (\x,-2.1);
    \node[below] at (\x,-2.1) {$\s$};
}
\end{tikzpicture}
\caption{Kitaev's method for implementing $\QFT_q$. The states below the circuit are those of ${\cal I}\otimes{\cal Y}$ after each step, in the ideal case where $\PE$ maps $\ket{0}_{\cal I}\ket{\psi_{q,a}}_{\cal Y}$ exactly to $\ket{a}_{\cal I}\ket{\psi_{q,a}}_{\cal Y}$. The shaded red box is the one that is only implemented approximately.}
\label{fig:kitaev}
\end{figure}

Kitaev presented a method to approximate the $\QFT_q$ unitary \cite{kitaev1996PhaseEst}, given a method for approximating $\QFT_{2^n}$ for any power of 2. This method consists of the following steps, also shown in \Cref{fig:kitaev}. Starting from $\ket{a}\ket{0}$ in two $n$-qubit registers, apply $I\otimes {\sf Unif}_q$ to get $\ket{a}\ket{\psi_{q,0}}$. Next apply {${\sf PhProd}_q$} to both registers, which results in $\ket{a}\ket{\psi_{q,a}}$. It then remains only to uncompute the first register. The state $\ket{\psi_{q,a}}$ is an $\omega_q^a$-eigenstate of $\Dec_q$, and as such it carries information about $a$ within its eigenvalue. We can then apply inverse phase estimation of the unitary $\Dec_q$, combined with some arithmetic, to uncompute $a$ from its register, resulting in $\ket{0}\ket{\psi_{q,a}}$. Finally we can swap the two registers. 

Apart from phase estimation, these operations are exact. Phase estimation, however, does not perfectly compute $a$, which is the source of error in this implementation of ${\sf QFT}_q$. Recall that phase estimation uses a quantum Fourier transform as a subroutine, although ${\sf QFT}_{N'}$ for an appropriate power of 2 is sufficient; we will use $N'\defeq 2^{n+4}$. Even when this is exact, phase estimation is still only correct with bounded error, but Kitaev also uses an approximate QFT, which adds to the error. Since controlled powers of the unitary ${\sf Dec}_q$ can be implemented using ${\sf CDec}_q$, which can be implemented in $O(n)$ gates, phase estimation can be approximately implemented in $O(n+\tilde{\textbf{Q}}_{2^{n+4}})$ gates. Here, for any integer $q'\geq 2$, we let $\tilde{\textbf{Q}}_{q'}$ denote the number of gates needed to implement $\QFT_{q'}$, or equivalently its inverse, to within error $\frac14$ in operator norm, using $O(\log q')$ ancilla qubits that start and end in $\ket{0}$, where the error is measured on the input register together with these ancillas. We assume $\tilde{\textbf{Q}}_{q'}\geq\log q'$. From the estimated phase, a rounding step recovers $a$ in $O({\bf M}(n))$ gates, after which the estimated phase can be uncomputed by running phase estimation in reverse. We discuss the phase estimation and rounding parts of the computation in more detail in the following section. 

As discussed above, ${\sf Unif}_q$ can be implemented using $O(n)$ gates, and ${\sf PhProd}_q$ can be implemented using $O({\bf M}(n))$ gates. 
The overall gate complexity of Kitaev's approximation of ${\sf QFT}_q$ is then:
\begin{equation}\label{eq:kitaev-cost}
O({\bf M}(n)+\tilde{\textbf{Q}}_{2^{n+4}}).
\end{equation}

\begin{remark}[The phase product]\label{rem:phprod}
The step $\ket{a}\ket{\psi_{q,0}}\mapsto\ket{a}\ket{\psi_{q,a}}$ of Kitaev's method does not strictly need integer multiplication. It needs the phase product ${\sf PhProd}_q$, and multiplying the contents of the two registers is only one way to implement it, which gives the bound $O({\bf M}(n))$. It is not known if an implementation of ${\sf PhProd}_q$ with $o({\bf M}(n))$ gates exists.
\end{remark}

\subsection{Transducer}\label{sec:kitaev-transducer}

We now describe how to use purification to get an exact transducer for ${\sf QFT}_q$ with the cost in \Cref{eq:kitaev-cost}.
Phase estimation cannot be purified directly using the techniques mentioned in \Cref{thm:purifier} and \Cref{thm:string-purifier} because what it computes with bounded error is not a \emph{string}, but a superposition over ``good'' strings. It is not possible to guarantee that one particular string $a$ will occur in the phase register of phase estimation with probability $>1/2$, because there may be two strings that are just as good estimates, and thus equally likely. We get around this by zooming out slightly from the phase estimation. While the phase estimation step cannot be guaranteed to produce a single unique ``good enough'' phase with probability $>1/2$, it turns out that a good enough phase, which does occur with probability more than $1/2$, just not uniquely, always rounds to the unique value $a$. Thus, taking the phase estimation combined with rounding, we do get something that can be purified using \Cref{thm:string-purifier}.

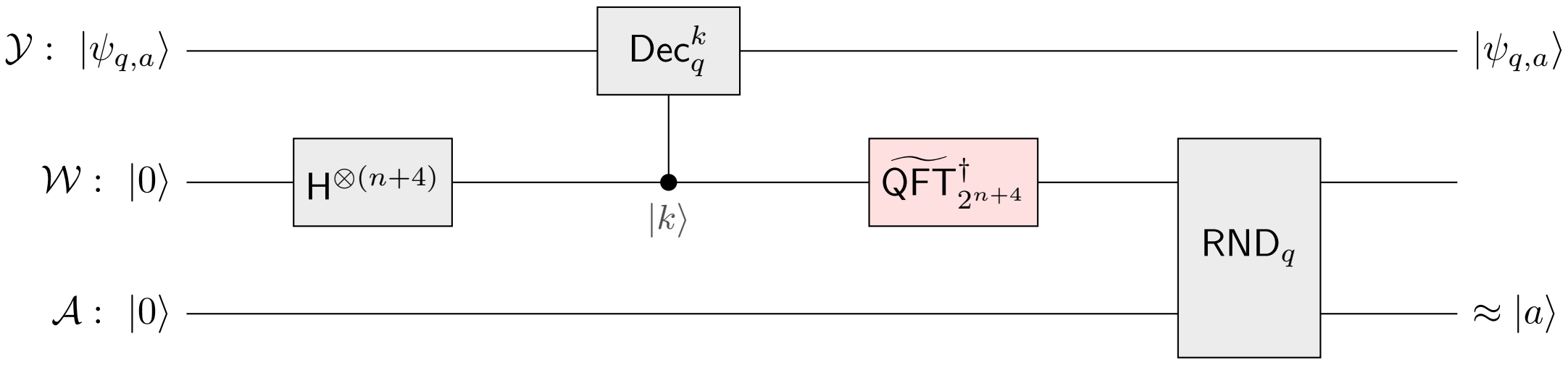
\begin{figure}[t]
\centering
\begin{tikzpicture}[
    font=\small,
    gate/.style={draw, fill=gray!15, align=center, inner sep=3pt, minimum height=0.8cm, minimum width=1.3cm},
    tall/.style={gate, minimum height=2.2cm},
    inexact/.style={fill=red!12},
    slice/.style={densely dashed, black!45},
    lab/.style={font=\footnotesize, text=black!70}
]
\begin{scope}[yshift=-4.3cm]
\foreach \y in {0,-1.2,-2.4} \draw (0,\y) -- (11.6,\y);
\node[left] at (0,0) {${\cal Y}:\ \ket{\psi_{q,a}}$};
\node[left] at (0,-1.2) {${\cal W}:\ \ket{0}$};
\node[left] at (0,-2.4) {${\cal A}:\ \ket{0}$};
\node[gate] at (1.7,-1.2) {${\sf H}^{\otimes(n+4)}$};
\node[gate] (dec) at (4.4,0) {$\Dec_q^k$};
\fill (4.4,-1.2) circle (2.2pt);
\draw (dec.south) -- (4.4,-1.2);
\node[lab, anchor=north] at (4.4,-1.25) {$\ket{k}$};
\node[gate, inexact] at (7.0,-1.2) {$\widetilde{\QFT}{}^\dagger_{2^{n+4}}$};
\node[gate, minimum height=2cm] at (9.7,-1.8) {$\RND_q$};
\node[right] at (11.6,0) {$\ket{\psi_{q,a}}$};
\node[right] at (11.6,-2.4) {$\approx\ket{a}$};
\end{scope}
\end{tikzpicture}
\caption{The phase estimation algorithm ${\sf A}_{\PE}$ of \Cref{lem:pe}, which approximates $\PE$. The second gate is $\CDec_q$, which applies $\Dec_q^k$ to ${\cal Y}$ controlled on the value $k$ of ${\cal W}$. Measuring ${\cal A}$ yields $a$ with probability at least $\frac23$. The shaded red box is the one that is only implemented approximately. Even with an exact inverse QFT, the circuit only computes $a$ with bounded error.}
\label{fig:kitaev-QFT}
\end{figure}

\begin{lemma}\label{lem:pe}
    Let $N'\defeq 2^{n+4}$ and let $\widetilde{\QFT}_{N'}^\dagger$ be a unitary with $\|\widetilde{\QFT}_{N'}^\dagger-\QFT_{N'}^\dagger\|\leq 
    \dfrac{1}{4}$ that can be implemented with $\tilde{\textbf{Q}}_{N'}$ gates. There is an algorithm ${\sf A}_{\PE}$ that acts on ${\cal Y}\otimes {\cal A}\otimes{\cal W}$ for ${\cal Y}\equiv{\cal A} \equiv \mathbb{C}^{2^n}$ such that, for every $a\in\{0,\dots,q-1\}$,
\[
{\sf A}_{\PE}\ket{\psi_{q,a}}_{\cal Y}\ket{0}_{\cal AW}=\ket{\psi_{q,a}}_{\cal Y}\ket{\Psi_a}_{\cal AW}
\]
for some unit vector $\ket{\Psi_a}$, such that measuring the register ${\cal A}$ of $\ket{\Psi_a}$ yields $a$ with probability at least $\frac{2}{3}$. If $q<2^n$, ${\sf A}_{\PE}\ket{z}\ket{0}=\ket{z}\ket{\Psi_0}$ for every $q\leq z<2^n$.
${\sf A}_{\PE}$ can be implemented using $O({\bf M}(n)+\tilde{\textbf{Q}}_{2^{n+4}})$ gates and $O(n)$ ancilla qubits.
\end{lemma}
\begin{proof}
We will use ${\cal W}\equiv \mathbb{C}^{2^{n+4}}$, so an initial state has the form: $\ket{\psi_{q,a}}_{\cal Y}\ket{0}_{\cal A}\ket{0}_{\cal W}$. The register ${\cal W}$ will serve as the phase register, and we will do phase estimation to $n+4$ bits of precision. From an estimated phase, we will compute $a$ into the register ${\cal A}$. 

Let $r_q(x)\defeq \left\lfloor\frac{xq}{N'}+\frac{1}{2}\right\rfloor \bmod q$. We define the following unitary:
    $$\RND_q\ket{x}_{\cal W}\ket{y}_{\cal A} \mapsto \ket{x}_{\cal W}\ket{y\oplus r_q(x)}_{\cal A}\,.$$
    This unitary can be implemented using reversible arithmetic with $O({\bf M}(n))$ gates and $O(n)$ ancillas. We can now define our algorithm as
    $${\sf A}_{\PE}=\big(\RND_q\big)_{{\cal W}{\cal A}}\,\big(\widetilde{\QFT}^\dagger_{N'}\big)_{\cal W}\big(\CDec_q\big)_{{\cal Y}{\cal W}}{{\sf H}_{\cal W}^{\otimes (n+4)}},$$
    where the unitaries are tensored with identity on the registers that they do not act on. This is also shown in \Cref{fig:kitaev-QFT}, and it is easy to check that it has the claimed gate complexity. The first three operations would be standard phase estimation of ${\sf Dec}_q$ if the ${\sf QFT}_{N'}$ were exact. As such, they still approximate phase estimation, which is anyway not exact. The final operation, ${\RND_q}$, computes $a$ from the phase estimate. Note that if we had used a $q$-dimensional register for ${\cal W}$ and ${\sf QFT}_q$, we would estimate the phase $a$ exactly, since $\ket{\psi_{q,a}}$ is an $\omega_q^a$-{eigenvector} of ${\sf Dec}_q$. However, ${\sf QFT}_q$ is precisely what we are trying to implement! We therefore use dimension $N'$ instead, necessitating the rounding step. 

We now analyze this algorithm. Let $R\defeq N'/q$. Since $q\leq 2^n$, we have $R\geq 16$. Assume $a\in\{0,\dots,q-1\}$. Applying ${\sf H}_{{\cal W}}^{\otimes (n+4)}$ gives $N'^{-1/2}\sum_{k=0}^{N'-1}\ket{\psi_{q,a}}_{\cal Y}\ket{k}_{\cal W}$. Since $\Dec_q^k\ket{\psi_{q,a}}=\omega_q^{ak}\ket{\psi_{q,a}}$, applying $\big(\CDec_q\big)_{{\cal Y}{\cal W}}$ then gives $\ket{\psi_{q,a}}_{\cal Y}\ket{\phi_a}_{\cal W}$, where
\[
\ket{\phi_a}\defeq\frac{1}{\sqrt{N'}}\sum_{k=0}^{N'-1}\omega_q^{ak}\ket{k}=\frac{1}{\sqrt{N'}}\sum_{k=0}^{N'-1}e^{2\pi i k(aR)/N'}\ket{k}.
\]
Note that the $(n+4)$-qubit state $\ket{\phi_a}$ is not the same as the $n$-qubit state $\ket{\psi_{q,a}}$. 
Define
\[
\ket{\Psi_a}\defeq\big(\RND_q\big)_{{\cal W}{\cal A}}\big(\widetilde{\QFT}^\dagger_{N'}\big)_{\cal W}\ket{\phi_a}_{\cal W}\ket{0}_{\cal A},
\qquad
\ket{\Psi^{\mathrm{ex}}_a}\defeq\big(\RND_q\big)_{{\cal W}{\cal A}}\big(\QFT^\dagger_{N'}\big)_{\cal W}\ket{\phi_a}_{\cal W}\ket{0}_{\cal A},
\]
and let $p_a$ and $p^{\mathrm{ex}}_a$ be the probabilities that measuring ${\cal A}$ in these states yields $a$. It is easy to check that on input $\ket{z}$ in ${\cal Y}$, for $z\in \{q,\dots, 2^n-1\}$, the result in ${\cal WA}$ is also $\ket{\Psi_0}$, since such inputs are also $(+1)$-eigenvectors. 

To complete the proof, we need to show that $p_a\geq \frac{2}{3}$. We first show that $p_a^{\rm ex}\geq \frac{11}{12}$. Let $X$ be the
outcome of measuring ${\cal W}$ after applying {${\sf QFT}^\dagger_{N'}$} to $\ket{\phi_a}$. Since $\RND_q$
writes $r_q(X)$ into ${\cal A}$, we have $p^{\mathrm{ex}}_a=\Pr[r_q(X)=a]$. This is standard phase estimation of the phase $a/q$ with $n+4$ bits of precision, that is, with
$3$ bits more than the $n+1$ bits of accuracy that we need to distinguish different values of $a/q$. By
\cite[Eq.~(5.34)]{nielsen2002QCQI} with $e=2^3-1$, the estimate $X/N'$ is accurate to
$n+1$ bits with probability at least $1-\frac{1}{2(e-1)}=\frac{11}{12}$: there is an
integer $j$ (which accounts for wrap-around) such that
\[
\Big|\frac{X}{N'}-\frac{a}{q}-j\Big|<\frac{1}{2^{n+1}}\leq\frac{1}{2q},
\]
where the last step uses $q\leq 2^n$. Multiplying by $q$ gives
$\big|\frac{Xq}{N'}-(a+jq)\big|<\frac12$, so
$\big\lfloor\frac{Xq}{N'}+\frac12\big\rfloor=a+jq$ and $r_q(X)=a$. Hence
$p^{\mathrm{ex}}_a\geq\frac{11}{12}$.
 
Replacing $\QFT^\dagger_{N'}$ by $\widetilde{\QFT}^\dagger_{N'}$ changes the final state only slightly. Since $\RND_q$ is unitary,
\[
\norm{\ket{\Psi_a}-\ket{\Psi^{\mathrm{ex}}_a}}=\norm{\big(\widetilde{\QFT}^\dagger_{N'}-\QFT^\dagger_{N'}\big)\ket{\phi_a}}\leq \frac{1}{4}.
\]
Let $\Pi_a\defeq I\otimes\ketbra{a}{a}_{{\cal A}}$, so that $1-p_a=\norm{(I-\Pi_a)\ket{\Psi_a}}^2$. Since $\norm{I-\Pi_a}\leq 1$, the triangle inequality gives
\[
\sqrt{1-p_a}\;\leq\;\norm{(I-\Pi_a)\ket{\Psi^{\mathrm{ex}}_a}}+\norm{\ket{\Psi_a}-\ket{\Psi^{\mathrm{ex}}_a}}\;\leq\;\sqrt{1-p^{\mathrm{ex}}_a}+\frac{1}{4}.
\]
Therefore, with $p^{\mathrm{ex}}_a\geq\frac{11}{12}$, this gives
$\sqrt{1-p_a}\leq\frac{1}{\sqrt{12}}+\frac14<0.54$, hence
\begin{equation*}
p_a>1-0.54^2>0.70>\tfrac23. \qedhere
\end{equation*}
\end{proof}

We have shown there exists an algorithm that can estimate $a$ from only $\ket{\psi_{q,a}}$ with bounded error. Using the purifier from \cite{belovs2024purifier} described in \Cref{thm:string-purifier}, we can now prove the following:

\begin{lemma}\label{lem:petransducer}
There is a transducer $S_{\PE}$, acting on ${\cal I}\otimes{\cal Y}\otimes{\cal Z}'$, where ${\cal I}\equiv{\cal Y}\equiv\mathbb{C}^{2^n}$ and ${\cal Z}'$ consists of several sub-registers including one counter and $O(n)$ additional qubits, such that:
\begin{enumerate}
\item its public space is ${\cal H}={\cal I}\otimes{\cal Y}\otimes\mathrm{span}\{\ket{0}_{{\cal Z}'}\}$, with admissible states ${\cal H}_{\rm adm}=\mathrm{span}\{\ket{0}_{\cal I}\ket{\psi_{q,a}}_{\cal Y}\ket{0}_{{\cal Z}'}:a\in\{0,\dots,q-1\}\}$;
\item for every $a\in\{0,\dots,q-1\}$, it exactly performs the transduction
\[
\ket{0}_{\cal I}\ket{\psi_{q,a}}_{\cal Y}\ket{0}_{{\cal Z}'}\;\rightsquigarrow\;\ket{a}_{\cal I}\ket{\psi_{q,a}}_{\cal Y}\ket{0}_{{\cal Z}'}
\]
with transduction complexity $O(1)$;
\item $S_{\PE}$ uses $m_{\rm pur}=4$ counter steps and $O(1)$ counter controls; and $O({\bf M}(n)+\tilde{\textbf{Q}}_{2^{n+4}})$ additional gates.
\end{enumerate}
\end{lemma}
\begin{proof}
We apply \Cref{thm:string-purifier} with oracle $O\defeq{\sf A}_{\PE}$ from \Cref{lem:pe}, and let $S_{\PE}\defeq S_{\rm pur}({\sf A}_{\PE})$. The register ${\cal A}'$ of the theorem is ${\cal I}$, and the registers other than ${\cal I}$ and ${\cal Y}$ form ${\cal Z}'={\cal CAWB}$, where we include the ancilla qubits of ${\sf A}_{\PE}$ in ${\cal W}$. For the basis $B_{\cal Y}$, we take the eigenbasis of $\Dec_q$, which consists of the states $\ket{\psi_{q,a}}$ for $0\leq a<q$ and $\ket{z}$ for $q\leq z<2^n$. By \Cref{lem:pe}, ${\sf A}_{\PE}$ is of the form in \Cref{eq:O-string-purifier}, with $b(a)=a$, $b(z)=0$ and $\delta=\frac16$. Items~1 and~2 then follow from \Cref{thm:string-purifier} with $y=0$, since $O(1/\delta)=O(1)$.

For item~3, by \Cref{thm:string-purifier}, $S_{\PE}$ makes $O(1)$ controlled calls to each of ${\sf A}_{\PE}$ and ${\sf A}_{\PE}^\dagger$, each of which costs $O({\bf M}(n)+\tilde{\textbf{Q}}_{2^{n+4}})$ gates by \Cref{lem:pe}; $m_{\rm pur}=4$ counter steps and $O(1)$ counter controls; and $O(n)$ additional gates.
\end{proof}

We use the two previous lemmas to construct an exact transducer for $\QFT_q$.

\begin{theorem}\label{thm:qfttransducer}
Let $q\geq 2$. There is a transducer $S_{\QFT}$, acting on ${\cal I}\otimes{\cal Z}$, where ${\cal I}\equiv\mathbb{C}^{2^n}$ and ${\cal Z}$ consists of several sub-registers including one counter and $O(n)$ additional qubits, such that:
\begin{enumerate}
\item its public space is ${\cal H}={\cal I}\otimes\mathrm{span}\{\ket{0}_{\cal Z}\}$, with admissible states ${\cal H}_{\rm adm}=\mathrm{span}\{\ket{a}_{\cal I}\ket{0}_{\cal Z}:a\in\{0,\dots,q-1\}\}$;
\item for every $a\in\{0,\dots,q-1\}$, it exactly performs the transduction
\[
\ket{a}_{\cal I}\ket{0}_{\cal Z}\;\rightsquigarrow\;\QFT_q\ket{a}_{\cal I}\ket{0}_{\cal Z}
\]
with transduction complexity $O(1)$;
\item for every $D\geq 1$, $S^{[D]}_{\QFT}$ is an exact $(D,m_{\rm pur})$-truncation of $S_{\QFT}$ (\Cref{def:exact-truncation}), for $m_{\rm pur}=4$, that can be implemented using $O({\bf M}(n)+\tilde{\textbf{Q}}_{2^{n+4}}+\log D)$ gates.
\end{enumerate}
\end{theorem}
\begin{proof}
Let $S_{\PE}$ be the transducer of \Cref{lem:petransducer}, acting on ${\cal I}\otimes{\cal Y}\otimes{\cal Z}'$, and define
\[
S_{\QFT}\defeq\SWAP_{{\cal I}{\cal Y}}^{\mathrm{pub}}\,\big(S_{\PE}\big)^\dagger\,({\sf PhProd}_q)^{\mathrm{pub}}_{{\cal I}{\cal Y}}\,(\Unif_q)^{\mathrm{pub}}_{\cal Y},
\]
where ${}^{\mathrm{pub}}$ means controlled on being in the public space of $S_{\PE}$, that is, on ${\cal Z}'$ being $\ket{0}$. By \Cref{claim:inverse}, $(S_{\PE})^\dagger$ is a transducer that maps $\ket{a}_{\cal I}\ket{\psi_{q,a}}_{\cal Y}\ket{0}_{{\cal Z}'}$ to $\ket{0}_{\cal I}\ket{\psi_{q,a}}_{\cal Y}\ket{0}_{{\cal Z}'}$ with transduction complexity $O(1)$. The other three operations act as the identity on its private space, so by \Cref{rem:public}, $S_{\QFT}$ also has transduction complexity $O(1)$, and its transduction action follows the steps of \Cref{fig:kitaev}, for all $a\in\{0,\dots,q-1\}$:
\[
\ket{a}_{\cal I}\ket{0}_{\cal Y}
\overset{\Unif_q}{\longmapsto}\ket{a}_{\cal I}\ket{\psi_{q,0}}_{\cal Y}
\overset{{\sf PhProd}_q}{\longmapsto}\ket{a}_{\cal I}\ket{\psi_{q,a}}_{\cal Y}
\overset{(S_{\PE})^\dagger}{\rightsquigarrow}\ket{0}_{\cal I}\ket{\psi_{q,a}}_{\cal Y}
\overset{\SWAP}{\longmapsto}\ket{\psi_{q,a}}_{\cal I}\ket{0}_{\cal Y},
\]
with ${\cal Z}'$ in $\ket{0}$ throughout. This establishes item~2, with ${\cal Z}={\cal Y}{\cal Z}'$. The inputs and outputs all have ${\cal Z}$ in $\ket{0}$, so by \Cref{rem:restrict}, we can restrict the public space to ${\cal I}\otimes\mathrm{span}\{\ket{0}_{\cal Z}\}$, establishing item~1.

For item~3, by \Cref{lem:petransducer}, $S_{\PE}$ uses $O({\bf M}(n)+\tilde{\textbf{Q}}_{2^{n+4}})$ gates, $m_{\rm pur}$ counter steps and $O(1)$ counter controls. The other operations use $O({\bf M}(n))$ gates, as discussed at the start of \Cref{sec:warm-up}, and checking whether ${\cal Z}'$ is $\ket{0}$ uses $O(n)$ gates and $O(1)$ counter controls. In $S_{\QFT}^{[D]}$, each counter step and counter control costs $O(\log D)$ gates, and since $S_{\QFT}$ uses $m_{\rm pur}$ counter steps, $S_{\QFT}^{[D]}$ is an exact $(D,m_{\rm pur})$-truncation by \Cref{claim:truncation}.
\end{proof}

$S_{\QFT}$ is exact because the purifier with an infinite counter is exact \cite[Theorem~3.7]{belovs2024purifier}. By item~3 and \Cref{lem:exact-truncation}, its truncation behaves exactly like $S_{\QFT}$ in the algorithm of \Cref{thm:transduction-alg} with $K$ calls, as long as $D>m_{\rm pur}K$. For the truncation of \cite[Section~4.1]{belovs2024purifier}, \cite[Proposition~4.3]{belovs2024purifier} gives the slightly better bound $D>2K$. Since $\log D=O(\log K)$, the truncation costs $O(n)$ gates and qubits as long as $K=2^{O(n)}$.

The transducer $S_{\QFT}$ uses two ingredients: an exact circuit for
$\ket{a}\ket{0}\mapsto\ket{a}\ket{\psi_{q,a}}$, and a bounded-error algorithm that reads
$a$ from $\ket{\psi_{q,a}}$. We use a purification to make this readout exact. The proof of
\Cref{thm:main} in the next section concerns an arbitrary unitary $U$ in place of
$\QFT_q$. Its proof has a similar approach where we prepare $U\ket{a}$ next to $\ket{a}$,
uncompute $a$, and swap. However, we do not use the aforementioned ingredients, but instead, we assume access to both an approximation $\tilde U$ of $U$ and a unitary ${\sf UCOPY}$ that
copies the states $U\ket{a}$. So \Cref{thm:qfttransducer} is
not an instance of \Cref{thm:main}. In \Cref{sec:application} we apply \Cref{thm:main}
itself to $\QFT_q$, which gives a second way to construct an exact transducer for $\QFT_q$, whose cost only depends on the cost of approximately implementing $\QFT_q$.

\section{Generic Construction}\label{sec:generic}

In this section, we prove {\Cref{thm:main-informal}}, which we state more formally as follows.

\begin{theorem}[Main Theorem]\label{thm:main}
    {Let $U$ be a unitary on $\CC^N$,} and write $\ket{\psi_a} = U\ket{a}$ for all $a \in \{0,1,\dots, N-1\}$. Let $\delta \in(0,\frac{1}{2}] $ and let $\tilde U$ be a unitary on $\CC^N\otimes{\cal N}$, for an ancilla register ${\cal N}$ of $r\geq 0$ qubits, that approximates $U$ in the sense that for all $a$:
    \begin{equation}\label{eq:ancilla-fidelity}\big|(\bra{\psi_a}\otimes\bra{0}_{\cal N})\,\tilde U\,(\ket{a}\otimes\ket{0}_{\cal N})\big|^2\geq \dfrac{1}{2}+\delta.\end{equation}
    Let ${\sf UCOPY}$ be the unitary that acts as
    $${\sf UCOPY}\ket{\psi_a}\ket{0} = \ket{\psi_a}\ket{\psi_a}$$
    for all $a\in \{0,1,\dots, N-1\}$. 
    There exists a transducer $S_U$ that acts on ${\cal I}\otimes{\cal Z}$, where ${\cal Z}$ consists of several sub-registers including three counters and $O(\log N+r)$ additional qubits, and ${\cal I}\equiv \mathbb{C}^N$, such that:
    \begin{enumerate}
        \item its public space is ${\cal H}={\cal I}\otimes \mathrm{span}\{\ket{0}_{\cal Z}\}$;
        \item for every $a\in\{0,\dots,N-1\}$, it exactly performs the transduction
        \[
        S_U:\ket{a}_{\cal I}\ket{0}_{\cal Z}\rightsquigarrow U\ket{a}_{\cal I}\ket{0}_{\cal Z}
        \]
        with transduction complexity $O(1/\delta)$;
        \item there is some constant $m$ such that {for every $D\geq 1$, $S_U^{[D]}$ is an exact $(D,m)$-truncation of $S_U$ (\Cref{def:exact-truncation}) that can be implemented using $O(1)$ controlled calls to each of $\tilde U$, $\tilde U^\dagger$, ${\sf UCOPY}$ and ${\sf UCOPY}^\dagger$, and $O(\log N+r+\log D)$ additional gates, on $O(\log N+r+\log D)$ qubits.}
    \end{enumerate}
\end{theorem}
We note that generally, $\log N+r$ will be dominated by the cost of implementing $\tilde{U}$ and ${\sf UCOPY}$.

By \Cref{lem:exact-truncation}, {item~3} allows us to replace $S_U$ by $S_U^{[D]}$ in the algorithm of \Cref{thm:transduction-alg} with $K<D/m$ calls, without changing its output. Such a truncation costs only $O(\log K)$ extra gates and qubits. However, generally a unitary computation, such as our motivating example, the QFT, will not be interesting to perform on its own, but will instead be interesting as a subroutine in a larger computation. Depending on the final context in which $S_U$ finds itself, an appropriate value of $D$ can be chosen.

\begin{remark}[Approximation in operator norm]\label{rem:informal}
An approximation in operator norm satisfies the hypothesis of \Cref{thm:main}. Suppose that $\norm{U{\otimes I_{\cal N}}-\tilde U}^2\leq\frac12-\delta$.  Then 
$$\frac12-\delta\geq \norm{\ket{\psi_a}\ket{0}-\ket{\tilde \psi_a}}^2=2-2{\rm Re}\braket{\psi_a,0}{\tilde\psi_a}$$
for every $a$, where $\ket{\tilde\psi_a}\defeq\tilde U\ket{a}\ket{0}_{\cal N}$. Thus
$|\braket{{\psi_a,0}}{\tilde\psi_a}|\geq\mathrm{Re}\braket{{\psi_a,0}}{\tilde\psi_a}\geq 1-\frac12\big(\frac12-\delta\big)=\frac34+\frac\delta2$, and hence
$|\braket{{\psi_a,0}}{\tilde\psi_a}|^2\geq\big(\frac34+\frac\delta2\big)^2=\frac12+\delta+\frac14\big(\delta-\frac12\big)^2\geq\frac12+\delta$.
The hypothesis of \Cref{thm:main} is strictly weaker. It only concerns the states $\tilde U\ket{a}{\ket{0}_{\cal N}}$ for basis states $\ket{a}$, and it does not depend on the phase of $\braket{{\psi_a,0}}{\tilde\psi_a}$. For example, $\tilde U=-U{\otimes I_{\cal N}}$ satisfies it with $\delta=\frac12$, although $\norm{U{\otimes I_{\cal N}}-\tilde U}=2$.
\end{remark}

\subsection{Proof of \Cref{thm:main}}

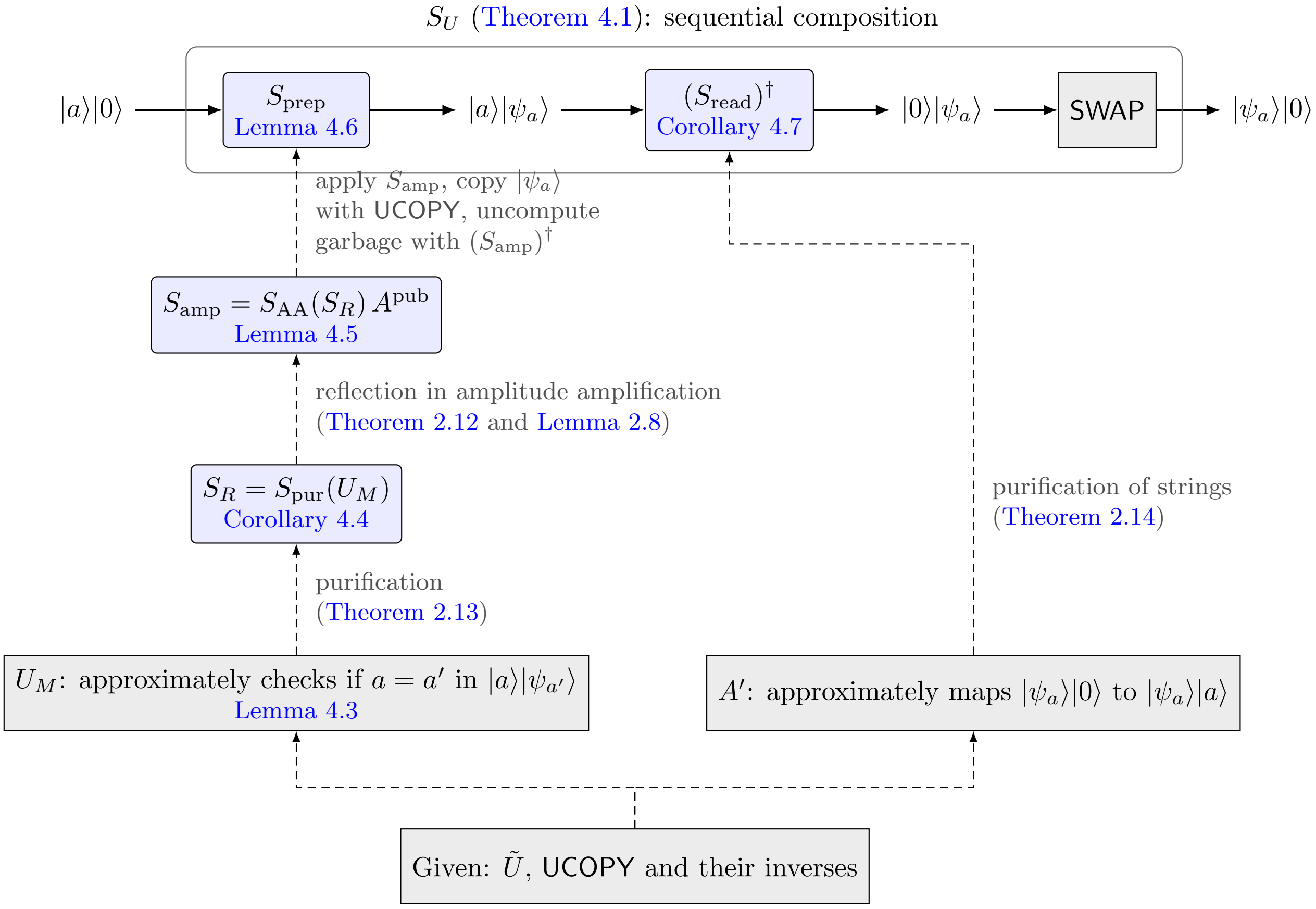
\begin{figure}[t]
\centering
\begin{tikzpicture}[
    font=\small,
    tr/.style={draw, rounded corners=2pt, fill=blue!8, align=center, inner sep=4pt, minimum height=0.95cm},
    un/.style={draw, fill=gray!15, align=center, inner sep=4pt, minimum height=0.95cm},
    flow/.style={-latex, thick},
    built/.style={-latex, densely dashed},
    lab/.style={font=\footnotesize, align=left, text=black!70}
]
\node (in) at (0,0) {$\ket{a}\ket{0}$};
\node[tr] (prep) at (2.6,0) {$S_{\rm prep}$\\[-1pt]{\footnotesize\Cref{lem:prep}}};
\node (s1) at (5.3,0) {$\ket{a}\ket{\psi_a}$};
\node[tr] (read) at (8.1,0) {$(S_{\rm read})^\dagger$\\[-1pt]{\footnotesize\Cref{cor:readout}}};
\node (s2) at (10.8,0) {$\ket{0}\ket{\psi_a}$};
\node[un] (swap) at (12.9,0) {$\SWAP$};
\node (out) at (15,0) {$\ket{\psi_a}\ket{0}$};
\draw[flow] (in)--(prep); \draw[flow] (prep)--(s1); \draw[flow] (s1)--(read);
\draw[flow] (read)--(s2); \draw[flow] (s2)--(swap); \draw[flow] (swap)--(out);
\draw[rounded corners=4pt, black!60] (1.2,-0.8) rectangle (13.85,0.8);
\node[anchor=south] at (7.5,0.85) {$S_U$ (\Cref{thm:main}): sequential composition};
\node[tr] (amp) at (2.6,-2.6) {$S_{\rm amp}=S_{\rm AA}(S_R)\,A^{\rm pub}$\\[-1pt]{\footnotesize\Cref{lem:Samp}}};
\node[tr] (sr) at (2.6,-5.0) {$S_R=S_{\rm pur}(U_M)$\\[-1pt]{\footnotesize\Cref{cor:SM}}};
\node[un] (um) at (2.6,-7.4) {$U_M$: approximately checks if $a=a'$ in $\ket{a}\ket{\psi_{a'}}$\\[-1pt]{\footnotesize\Cref{lem:UM}}};
\draw[built] (amp)--(prep) node[lab, midway, right=3pt] {apply $S_{\rm amp}$, copy $\ket{\psi_a}$\\with ${\sf UCOPY}$, uncompute\\garbage with $(S_{\rm amp})^\dagger$};
\draw[built] (sr)--(amp) node[lab, midway, right=3pt] {reflection in amplitude amplification\\(\Cref{thm:amp-amp,lem:functional})};
\draw[built] (um)--(sr) node[lab, midway, right=3pt] {purification\\(\Cref{thm:purifier})};
\node[un] (ap) at (11.2,-7.4) {$A'$: approximately maps $\ket{\psi_a}\ket{0}$ to $\ket{\psi_a}\ket{a}$};
\draw[built] (ap.north) -- (11.2,-1.7) -| (read.south);
\node[lab, anchor=west] at (11.3,-5.0) {purification of strings\\(\Cref{thm:string-purifier})};
\node[un] (base) at (6.9,-9.6) {Given: $\tilde U$, ${\sf UCOPY}$ and their inverses};
\draw[built] (base.north) -- (6.9,-8.6) -| (um.south);
\draw[built] (base.north) -- (6.9,-8.6) -| (ap.south);
\end{tikzpicture}
\caption{The structure of the transducer $S_U$ of \Cref{thm:main}. The top row shows the states of ${\cal I}\otimes{\cal Q}$ as $S_U$ is applied to $\ket{a}\ket{0}$, with all other registers in $\ket{0}$. A dashed arrow from one box to another indicates that the first is used to construct the second. Rounded boxes are exact transducers, and square boxes are unitaries. The unitaries $U_M$ and $A'$ only succeed with probability at least $\frac12+\delta$, and purifying them gives exact transducers. In addition, $\tilde U$ is used directly in $S_{\rm amp}$, to prepare the initial state of the amplitude amplification, and ${\sf UCOPY}$ is used directly in $S_{\rm prep}$.}
\label{fig:structure}
\end{figure}

We start by giving a high-level overview of the proof. 
The structure of the construction is shown in \Cref{fig:structure}.
We first show, in \Cref{sec:power-of-two}, that we can assume, without loss of generality, that $N$ is a power of 2.

We next show, in \Cref{sec:a.0-a.psi_a}, how to implement a transducer for the map 
\begin{equation}
    \ket{a}\ket{0}\mapsto \ket{a}\ket{\psi_a}.\label{eq:a.0-a.psi_a}
\end{equation}
It is simple to approximate this map using ${\sf CNOT}$ gates and $\tilde{U}$. To get an exact transducer, we use the exact amplitude amplification transducer of~\cite{jeffery2026groundStatePrep} (see \Cref{thm:amp-amp}), for which we need a transducer for reflecting around states of the form $\ket{a}\ket{\psi_a}$, which we implement by purifying (see \Cref{thm:purifier}) a certain map that we can approximately implement using $\tilde{U}$: namely, map $\ket{a}\ket{\psi_{a'}}$ approximately to $\ket{a}\ket{a'}$ using $\tilde{U}$, and check if $a=a'$.

Next we show, in \Cref{sec:psi_a.0-psi_a.a}, how to implement a transducer for the map
\begin{equation}\label{eq:psi_a.0-psi_a.a}
    \ket{\psi_a}\ket{0}\mapsto \ket{\psi_a}\ket{a}.
\end{equation}
This is again easy to approximate using ${\sf UCOPY}$ and $\tilde{U}^\dagger$, and then since the desired contents of the second register is just a classical string, we can purify this map using \Cref{thm:string-purifier}. 

Having implemented transducers for these two maps, a sequential composition of the map in \Cref{eq:a.0-a.psi_a}, {the inverse of the map in \Cref{eq:psi_a.0-psi_a.a}, and a swap,} gives the desired map, which we describe formally in \Cref{sec:final-comp}.

\subsubsection{Without loss of generality, $N$ is a power of 2}\label{sec:power-of-two}

To later apply \Cref{thm:string-purifier}, we need $N$ to be a power of 2. We show that we can assume this without loss of generality. Let $N'$ be the smallest power of 2 such that $N\leq N'$. We can extend $\tilde{U}$, which acts on $\mathrm{span}\{\ket{0},\dots,\ket{N-1}\}{\otimes{\cal N}}$ to a unitary $\tilde{U}'$ on $\mathrm{span}\{\ket{0},\dots,\ket{N'-1}\}{\otimes{\cal N}}$ by:
$$\tilde{U}'\ket{a}{\ket{z}}=\left\{\begin{array}{ll}
\tilde{U}\ket{a}{\ket{z}} &\mbox{if }a<N\\
\ket{a}{\ket{z}} & \mbox{else,}
\end{array}\right.$$
for every basis state $\ket{z}$ of the ancilla ${\cal N}$.
Clearly this can be implemented using 1 call to $\tilde{U}$, and $O(\log N)=O(\log N')$ additional gates to check if $a<N$. Similarly, defining $\ket{\psi_a}\defeq\ket{a}$ for $a\geq N$, ${\sf UCOPY}'$ can be implemented using a comparison, and then either a call to ${\sf UCOPY}$ or $O(\log N)$ ${\sf CNOT}$ gates. We therefore assume from now on that $N$ is a power of 2.

\subsubsection{A transducer for $\ket{a}\ket{0}\mapsto\ket{a}\ket{\psi_a}$}\label{sec:a.0-a.psi_a} 

Let $\ket{\tilde\psi_a}\defeq \tilde{U}\ket{a}{\ket{0}_{\cal N}}$. Note that we can easily implement the approximate map:
$$A:\ket{a}\ket{0}{\ket{0}_{\cal N}}\mapsto \ket{a}\ket{a}{\ket{0}_{\cal N}}\overset{I\otimes \tilde{U}}{\longmapsto}\ket{a}\ket{\tilde\psi_a}=:\ket{\pi_a}.$$
The idea will be to use the amplitude amplification transducer from \cite{jeffery2026groundStatePrep}, described in \Cref{thm:amp-amp}, to amplify the part of this state in
$$M=\mathrm{span}\{\ket{a}\ket{\psi_{a}}\ket{0}_{\cal N}:a\in\{0,\dots,N-1\}\}.$$
We have
\begin{equation}\label{eq:mu_a}
    \mu_a\defeq \norm{\Pi_M\ket{\pi_a}}^2 = |\braket{{\psi_a,0}}{\tilde\psi_a}|^2 {\geq\frac12+\delta},
\end{equation}
{by \eqref{eq:ancilla-fidelity},} so the transduction complexity of the amplitude amplification will be $O(1)$. But in order to implement this amplitude amplification, we need a transducer that reflects around $M$. For this we use the following.

\begin{lemma}\label{lem:UM}
 There is a unitary $U_M$ that acts on $\mathbb{C}^N\otimes\mathbb{C}^N\otimes{{\cal N}\otimes}{\cal A}\otimes{\cal W}$ for ${\cal A}$ {of dimension 2 and ${\cal W}$ a copy of $\mathbb{C}^N\otimes{\cal N}$}, such that:
    \begin{enumerate}
        \item For any $a,a'\in \{0,\dots,N-1\}$ and any $z\in\{0,\dots,2^r-1\}$, $U_M\ket{a}\ket{\psi_{a'}}{\ket{z}_{\cal N}}\ket{0}_{\cal A}\ket{0}_{\cal W}=\ket{a}\ket{\psi_{a'}}{\ket{z}_{\cal N}}\ket{{\phi_{a,a',z}}}_{\cal AW}$ where $\ket{{\phi_{a,a',z}}}=\sqrt{p_0}\ket{0}_{\cal A}\ket{\phi_0}_{\cal W}+\sqrt{p_1}\ket{1}_{\cal A}\ket{\phi_1}_{\cal W}$. If $a=a'$ {and $z=0$}, then $p_1\geq \dfrac{1}{2}+\delta$. {Otherwise,} $p_0\geq \dfrac{1}{2}+\delta$. 
        \item $U_M$ can be implemented using one call to each of ${\sf UCOPY}$ and $\tilde{U}^\dagger$, and $O(\log N+r)$ additional gates.
    \end{enumerate}
\end{lemma}
\begin{proof}
    To implement $U_M$, first use $\sf UCOPY$ to copy $\ket{\psi_{a'}}$ into {the first part of} ${\cal W}$:
    $$\ket{a}\ket{\psi_{a'}}{\ket{z}}_{\cal N}\ket{0}_{\cal A}\ket{0}_{\cal W}\mapsto \ket{a}\ket{\psi_{a'}}{\ket{z}}_{\cal N}\ket{0}_{\cal A}\ket{{\psi_{a'},0}}_{\cal W}.$$
    Next, apply $\tilde{U}^\dagger$ to $\cal W$ to get:
    \begin{align*}
    \ket{a}\ket{\psi_{a'}}{\ket{z}}_{\cal N}\ket{0}_{\cal A}\tilde{U}^\dagger\ket{{\psi_{a'},0}}_{\cal W}
    &=\ket{a}\ket{\psi_{a'}}{\ket{z}}_{\cal N}\ket{0}_{\cal A}({\braket{\tilde\psi_{a'}}{\psi_{a'},0}\ket{a',0}}_{\cal W}+\ket{a'\bot}_{\cal W}),
    \end{align*}
    {where $\ket{a'\bot}$ is orthogonal to $\ket{a',0}$, and $|\braket{\tilde\psi_{a'}}{\psi_{a'},0}|^2\geq\frac12+\delta$ by \eqref{eq:ancilla-fidelity}.}
    Finally, letting $b(a,a',z)=1$ if and only if $a=a'$ and $z=0$, compute this bit as a function of the values in the first register, ${\cal N}$ and the first part of ${\cal W}$, and add it into ${\cal A}$, completing the action of $U_M$. The resulting state has the form $\ket{a}\ket{\psi_{a'}}\ket{z}\ket{\phi_{a,a',z}}$ where the first term of $\ket{\phi_{a,a',z}}$ is $\braket{\tilde\psi_{a'}}{{\psi_{a'},0}}\ket{b(a,a',z)}{\ket{a',0}}_{\cal W}$, and the second term is something orthogonal. Let $p_{b(a,a',z)}$ be the probability of measuring $b(a,a',z)$ in register $\mathcal{A}$. Then
    \begin{align*}
        p_{b(a,a',z)}&=\norm{\left(\ket{b(a,a',z)}\bra{b(a,a',z)}_{\cal A}\otimes I_{\cal W}\right)\ket{{\phi_{a,a',z}}}}^2\\
        &\geq \norm{\left(\ket{b(a,a',z)}\bra{b(a,a',z)}_{\cal A}\otimes I_{\cal W}\right) \braket{\tilde\psi_{a'}}{{\psi_{a'},0}}\ket{b(a,a',z)}_{\cal A}\ket{a',0}_{\cal W}}^2\\
        &=|\braket{\tilde\psi_{a'}}{{\psi_{a'},0}}|^2\geq\frac{1}{2}+\delta.\qedhere
    \end{align*}
\end{proof}

The unitary $U_M$ implements the reflection around the marked space imperfectly, but we can get an exact transducer using the purifier of~\Cref{thm:purifier}.

\begin{corollary}\label{cor:SM}
Let $U_M$ be as in \Cref{lem:UM}, which computes the bit {$b(a,a',z)$, which is 1 if and only if $a=a'$ and $z=0$,} with success probability
at least $\frac12+\delta$. There is a transducer
$S_R$, acting on ${\cal Y}\equiv \mathbb{C}^N\otimes\mathbb{C}^N{\otimes{\cal N}}$, a counter
${\cal C}'$ and the registers ${\cal A}$ and ${\cal W}$ of \Cref{lem:UM}, such that:
\begin{enumerate}
\item its public space is ${\cal H}={\cal Y}\otimes\mathrm{span}\{\ket{0}_{{\cal C}'}\ket{0}_{\cal A}\ket{0}_{\cal W}\};$
\item for every $a,a'\in\{0,\dots,N-1\}$ and every $z\in\{0,\dots,2^r-1\}$, it exactly performs the transduction
$$
\ket{a}\ket{\psi_{a'}}\ket{z}_{\cal N}\ket{0}_{{\cal C}'}\ket{0}_{\cal A}\ket{0}_{\cal W}\rightsquigarrow(-1)^{{b(a,a',z)}}\ket{a}\ket{\psi_{a'}}\ket{z}_{\cal N}\ket{0}_{{\cal C}'}\ket{0}_{\cal A}\ket{0}_{\cal W}
$$
with transduction complexity $O(1/\delta)$. 
On the public space, this is the reflection
$I-2\Pi_M$;
\item $S_R$ makes $O(1)$ controlled calls to each of ${\sf UCOPY}$, ${\sf UCOPY}^\dagger$, $\tilde U$ and $\tilde U^\dagger$; 4 counter steps, and $O(1)$ counter controls; and $O(\log N+r)$ additional gates. 
\end{enumerate}
\end{corollary}
\begin{proof}
For items 1 and 2, we apply \Cref{thm:purifier} with oracle $O\defeq U_M$. Its auxiliary register ${\cal Y}$ has orthonormal basis
$B_{\cal Y}=\{\ket{a}\ket{\psi_{a'}}{\ket{z}}\}_{a,a',z}$. {Its counter is ${\cal C}'$, to distinguish it from the counter ${\cal C}$ of \Cref{thm:amp-amp}. }Its answer register ${\cal A}$ and workspace ${\cal W}$ are those of 
\Cref{lem:UM}, and $b(a,a',z)=1$ if and only if $a=a'$ and $z=0$. By \Cref{lem:UM}, item 1, $U_M$ implements a map of the form $O$ in \Cref{eq:O-purifier} expected by \Cref{thm:purifier}. Thus, by \Cref{thm:purifier}, letting $S_R=S_{\rm pur}(U_M)$, its transduction action is exactly
$$\ket{a}\ket{\psi_{a'}}{\ket{z}}\ket{0}\ket{0}\ket{0}\rightsquigarrow (-1)^{b(a,a',z)}\ket{a}\ket{\psi_{a'}}{\ket{z}}\ket{0}\ket{0}\ket{0},$$
as claimed, with transduction complexity $O(1/\delta)$, establishing item 2. 

For item~3, by \Cref{thm:purifier}, $S_{\rm pur}(U_M)$ makes $O(1)$ controlled calls to each of $U_M$ and
$U_M^\dagger$; 4 counter steps and $O(1)$ counter controls; and $O(\log\dim{\cal W})=O(\log N+r)$ additional gates. By \Cref{lem:UM}, each call to $U_M$ uses one call to each of ${\sf UCOPY}$ and
$\tilde U^\dagger$, plus $O(\log N+r)$ gates each. 
\end{proof}

We can now compose $A$ and $S_R$ into the amplitude amplification transducer to get the following:

\begin{lemma}\label{lem:Samp}
There is a transducer $S_{\rm amp}$ acting on ${\cal I}\otimes {\cal Q}\otimes {\cal F}\otimes{\cal C}\otimes{\cal Z}''$, where:
${\cal F}$ is a single-qubit register;
${\cal C}$ is a counter; ${\cal I},{\cal Q}\equiv\mathbb{C}^N$; and ${\cal Z}''$ consists of several sub-registers including one counter and $O(\log N+r)$ additional qubits, such that:
\begin{enumerate}
\item its public space is ${\cal H}={\cal I}\otimes{\cal Q}\otimes \mathrm{span}\{\ket{0}_{{\cal Z}''}\}\otimes\left(\mathrm{span}\{\ket{0}_{\cal F}\ket{0}_{\cal C}\}\oplus \mathrm{span}\{\ket{1}_{\cal F}\}\otimes {\cal C}\right)$,
with {admissible} states ${\cal H}_{\rm adm}={\cal I}\otimes \mathrm{span}\{\ket{0}_{{\cal QFC}{\cal Z}''}\}$;
\item for every $a\in\{0,1,\dots,N-1\}$, it performs the transduction
$$
\ket{a}_{\cal I}\ket{0}_{\cal Q}\ket{0}_{\cal F}\ket{0}_{\cal C}\ket{0}_{{\cal Z}''}
\;\rightsquigarrow\;
\ket{a}_{\cal I}\ket{\psi_a}_{\cal Q}\ket{1}_{\cal F}\ket{\lambda_a}_{\cal C}\ket{0}_{{\cal Z}''}
$$
{exactly, with} transduction complexity
$O(1/\delta)$, where
$\ket{\lambda_a}$ is a unit vector that depends only on
{$a$};
\item {$S_{\rm amp}$ makes} $O(1)$ controlled calls to each of
$\tilde U$, $\tilde U^\dagger$, ${\sf UCOPY}$ and ${\sf UCOPY}^\dagger$; $O(1)$ counter {steps} and $O(1)$ counter controls; and $O(\log N+r)$ additional gates. 
\end{enumerate}
\end{lemma}

\begin{proof}
We will apply \Cref{lem:functional} with $S_{\rm AA}(R)$ from \Cref{thm:amp-amp} playing the role of $S(O)$, which acts on a space ${\cal O}\otimes {\cal X}$, where ${\cal O}={\cal I}\otimes {\cal Q}\otimes{\cal N}\equiv \mathbb{C}^N\otimes\mathbb{C}^N\otimes{\cal N}$, and ${\cal X}={\cal G}\otimes {\cal F}\otimes {\cal C}$. The role of $S'$ will be played by $S_R$ from \Cref{cor:SM}, whose transduction action is indeed the desired $R$, and which acts on ${\cal O}\otimes {\cal K}$ with public space ${\cal O}\otimes\mathrm{span}\{\ket{0}_{\cal K}\}$ for ${\cal K}={\cal C}'\otimes{\cal A}\otimes {\cal W}$. Then $\tilde{S}_{\rm amp}\defeq S(S')$ acts on 
$$\underbrace{{\cal I}\otimes {\cal Q}\otimes{\cal N}}_{={\cal O}}\otimes \underbrace{{\cal G}\otimes {\cal F}\otimes {\cal C}}_{={\cal X}}\otimes \underbrace{{\cal C}'\otimes {\cal A}\otimes {\cal W}}_{={\cal K}} \otimes {\cal J},$$
where ${\cal J}=\mathrm{span}\{\ket{0},\dots,\ket{c}\}$, where $c$ is the number of calls $S_{\rm AA}(R)$ makes to $R$, which is $O(1)$, as required by \Cref{lem:functional}. \Cref{thm:amp-amp} is stated for a single initial state, whereas here the initial state $\ket{\pi_a}$ depends on $a$. Both $A$ and $R$ are controlled on ${\cal I}$, that is, $A=\sum_a\ketbra{a}{a}_{\cal I}\otimes A_a$ with $A_a\ket{0}_{{{\cal Q}{\cal N}}}=\ket{\tilde\psi_a}$, and $R=\sum_a\ketbra{a}{a}_{\cal I}\otimes(I-2\ketbra{{\psi_a,0}}{{\psi_a,0}})$, and no other operation of $S_{\rm AA}$ depends on $A$, $R$ or $\mu$ (\Cref{thm:amp-amp}, item 3). So on each block $\ket{a}_{\cal I}$, $S_{\rm AA}(R)$ acts as the transducer of \Cref{thm:amp-amp} with ${\cal V}={\cal Q}\otimes{\cal N}$ and initial state $\ket{\tilde\psi_a}$. The catalysts for different $a$ are orthogonal, so the transduction complexity on superpositions over $a$ is at most the maximum over all $a$. Then by \Cref{lem:functional}, the transduction action of $\tilde S_{\rm amp}$ is 
\begin{align*}
    \ket{a}_{\cal I}\ket{\tilde \psi_a}_{{{\cal Q}{\cal N}}}\ket{0}_{\cal G}\ket{0}_{\cal F}\ket{0}_{\cal C} &\rightsquigarrow \frac{\Pi_M(\ket{a}_{\cal I}\ket{\tilde \psi_a}_{{{\cal Q}{\cal N}}})}{\norm{\Pi_M(\ket{a}_{\cal I}\ket{\tilde \psi_a}_{{{\cal Q}{\cal N}}})}}\ket{0}_{\cal G}\ket{1}_{\cal F}\ket{\tilde\lambda_a}_{\cal C}\\
    &= \frac{\braket{{\psi_a,0}}{\tilde\psi_a}}{|\braket{{\psi_a,0}}{\tilde\psi_a}|}\ket{a}_{\cal I}\ket{\psi_a,0}_{\cal QN}\ket{0}_{\cal G}\ket{1}_{\cal F}\ket{\tilde\lambda_a}_{\cal C}
\end{align*}
for some unit vector $\ket{\tilde\lambda_a}$ that depends only on $\mu_a= \norm{\Pi_M(\ket{a}\ket{{\tilde\psi_a}})}^2 = |\braket{{\psi_a,0}}{\tilde\psi_a}|^2$ (see \Cref{eq:mu_a}). Define ${\ket{\lambda_a}\defeq} \frac{\braket{{\psi_a,0}}{\tilde\psi_a}}{|\braket{{\psi_a,0}}{\tilde\psi_a}|}\ket{\tilde\lambda_a}$, so the transduction action is:
$$\tilde S_{\rm amp}:\ket{a}_{\cal I}\ket{\tilde \psi_a}_{{{\cal Q}{\cal N}}}\ket{0}_{\cal G}\ket{0}_{\cal F}\ket{0}_{\cal C} \rightsquigarrow \ket{a}_{\cal I}\ket{\psi_a}_{\cal Q}{\ket{0}_{\cal N}}\ket{0}_{\cal G}\ket{1}_{\cal F}\ket{\lambda_a}_{\cal C}.$$
By \Cref{lem:functional}, the transduction complexity is
$$W(\tilde S_{\rm amp})\leq O(W(S_{\rm AA}(R))\cdot W(S')) = O(1/{\delta}),$$
since $\mu_a =\Omega(1)$; and $\tilde S_{\rm amp}$ uses the same operations as $S_{\rm AA}(R)$, except its controlled calls to $R$ are replaced by controlled calls to $S_R$, meaning it uses, by \Cref{thm:amp-amp}: $O(1)$ controlled calls to $A$, $A^\dagger$ and $S_R$; 1 counter step, and $O(1)$ counter controls; and $O(\log\dim {\cal V})=O(\log \dim {\cal O})=O(\log N+r)$ additional gates.
By \Cref{cor:SM}, each call to $S_R$ uses $O(1)$ calls to ${\sf UCOPY}$, ${\sf UCOPY}^\dagger$, $\tilde U$ and $\tilde U^\dagger$; 4 counter steps and $O(1)$ counter controls; and $O(\log N+r)$ additional gates.

To complete the proof, let $S_{\rm amp}\defeq \tilde{S}_{\rm amp}\,A^{\rm pub}$, where $A^{\rm pub}$ is $A$ applied to ${\cal I}\otimes {\cal Q}\otimes{\cal N}$ controlled on {${\cal G}$, }${\cal F}$, ${\cal C}$, ${\cal C}'$, ${\cal A}$, ${\cal W}$ and ${\cal J}$ being $\ket{0}$, which can be implemented using counter controls, $O(\log N+r)$ other gates, and a controlled application of $A$. Since $A\ket{a}\ket{0}{\ket{0}_{\cal N}}=\ket{a}\ket{\tilde\psi_a}$,
$$S_{\rm amp}: \ket{a}_{\cal I}\ket{0}_{\cal Q}{\ket{0}_{\cal N}}\ket{0}_{\cal G}\ket{0}_{\cal F}\ket{0}_{\cal C}\rightsquigarrow \ket{a}_{\cal I}\ket{\psi_a}_{\cal Q}{\ket{0}_{\cal N}}\ket{0}_{\cal G}\ket{1}_{\cal F}\ket{\lambda_a}_{\cal C},$$
and the transduction complexity is the same as that of $\tilde S_{\rm amp}$, by \Cref{rem:public}.
The public space of $\tilde S_{\rm amp}$, and hence of $S_{\rm amp}$, is that of $S_{\rm AA}$ in \Cref{thm:amp-amp} with ${\cal V}={\cal I}\otimes{\cal Q}{\otimes{\cal N}}$, tensored with $\mathrm{span}\{\ket{0}_{{\cal C}'{\cal A}{\cal W}{\cal J}}\}$. The transduction above has {$\ket{0}_{\cal N}\ket{0}_{\cal G}$} on both sides, so by \Cref{rem:restrict}, we can restrict the public space to {${\cal N}$ and ${\cal G}$ being $\ket{0}$}. This gives item 1, with ${\cal Z}''={{\cal N}\otimes}{\cal G}\otimes{\cal C}'\otimes{\cal A}\otimes{\cal W}\otimes{\cal J}$.
\end{proof}

This is not exactly what we need, because of the garbage $\ket{\lambda_a}$. However, since we can copy the states $\ket{\psi_a}$, we can copy it into a new register, and then uncompute the garbage. 
\begin{lemma}\label{lem:prep}
There is a transducer {$S_{\rm prep}$}, acting on ${\cal I}\otimes {\cal Q}\otimes {\cal Z}'$, where ${\cal I}\equiv {\cal Q}\equiv \mathbb{C}^N$ and ${\cal Z}'$ consists of several sub-registers, including two counters and $O(\log N+r)$ additional qubits, such that:
\begin{enumerate}
\item its public space is ${\cal H}={\cal I}\otimes {\cal Q}\otimes\mathrm{span}\{\ket{0}_{{\cal Z}'}\}$, with admissible states ${\cal H}_{\rm adm}={\cal I}\otimes\mathrm{span}\{\ket{0}_{{\cal Q}{\cal Z}'}\}$;
\item for every $a\in \{0,1,\dots,N-1\}$, it performs the transduction
\[
\ket{a}_{\cal I}\ket{0}_{\cal Q}\ket{0}_{{\cal Z}'}\;\rightsquigarrow\;\ket{a}_{\cal I}\ket{\psi_a}_{\cal Q}\ket{0}_{{\cal Z}'}
\]
{exactly, with} transduction complexity
$O(1/\delta)$;
\item {$S_{\rm prep}$ makes} $O(1)$ controlled calls to each of
$\tilde U$, $\tilde U^\dagger$, ${\sf UCOPY}$ and ${\sf UCOPY}^\dagger$; $O(1)$ counter steps and $O(1)$ counter controls; and $O(\log N+r)$ additional gates.
\end{enumerate}
\end{lemma}
\begin{proof}
Let $S_{\rm amp}$ be the transducer from \Cref{lem:Samp}, acting on ${\cal I}\otimes{\cal Q}\otimes {\cal F}\otimes{\cal C}\otimes {\cal Z}''$. Let ${V}$ be the unitary on ${\cal I}\otimes {\cal Q}\otimes {{\cal R}\otimes {\cal F}\otimes {\cal C}\otimes {\cal Z}''}$ that applies ${\sf UCOPY}$ from ${\cal Q}$ to ${\cal R}$ controlled on being in the public space of $S_{\rm amp}$, that is, on ${\cal Z}''$ being 0, and either ${\cal F}=1$ or ${\cal C}=0$. 
Let $S_1$ be the sequential composition of $S_{\rm amp}\otimes I_{\cal R}$ (see \Cref{claim:tensor}) with ${V}$: $S_1={V}(S_{\rm amp}\otimes I_{\cal R})$. By \Cref{rem:public} and \Cref{lem:Samp}, $S_1$ has transduction action $U_1$, where for all $a\in \{0,\dots,N-1\}$,
\begin{equation}\label{eq:U_1}
U_1:\ket{a}_{\cal I}\ket{0}_{\cal Q}\ket{0}_{\cal R}\ket{0}_{\cal F}\ket{0}_{\cal C}\ket{0}_{{\cal Z}''}\mapsto \ket{a}_{\cal I}\ket{\psi_a}_{\cal Q}\ket{\psi_a}_{\cal R}\ket{1}_{\cal F}\ket{\lambda_a}_{\cal C}\ket{0}_{{\cal Z}''},
\end{equation}
with transduction complexity $W(S_1)=W(S_{\rm amp})=O(1/\delta)$. 

Let $S_2$ be the inverse of the transducer from \Cref{lem:Samp} acting now on ${\cal I}\otimes {\cal R}\otimes {\cal F}\otimes{\cal C}\otimes {\cal Z}''$, so tensored with the identity on the rest of the space. By \Cref{claim:inverse}, and \Cref{lem:Samp} item 2, it has transduction action $U_2$, where for every $a\in\{0,\dots,N-1\}$,
\begin{equation}\label{eq:U_2}
U_2:\ket{a}_{\cal I}\ket{\psi_a}_{\cal R}\ket{1}_{\cal F}\ket{\lambda_a}_{\cal C}\ket{0}_{{\cal Z}''}\mapsto \ket{a}_{\cal I}\ket{0}_{\cal R}\ket{0}_{\cal F}\ket{0}_{\cal C}\ket{0}_{{\cal Z}''},
\end{equation}
with transduction complexity $W(S_2)=O(1/\delta)$. 

Finally, we let $S_{\rm prep}$ be the sequential {composition} of $S_1$ and $S_2$ using \Cref{thm:seq-composition}. The public space of both $S_1$ and $S_2$ is the space in which ${\cal Z}''$ is 0, and either ${\cal F}$ is 1 or ${\cal C}$ is 0, which can be checked in $O(\log N+r)$ basic gates (we use a counter flag so that checking ${\cal C}=0$ takes $O(1)$ gates; see the discussion in \Cref{sec:truncation}). $S_1$ uses one controlled call to ${\sf UCOPY}$ and $O(\log N+r)$ gates for $V$; and for $S_{\rm amp}$, the resources of  \Cref{lem:Samp} item 3.
$S_2$ also uses the resources of \Cref{lem:Samp} item 3. 
This establishes item 3.

Combining \Cref{eq:U_1,eq:U_2}, the transduction action is thus:
$$ \ket{a}_{\cal I}\ket{0}_{\cal Q}\ket{0}_{\cal R}\ket{0}_{\cal F}\ket{0}_{\cal C}\ket{0}_{{\cal Z}''}\overset{U_1}{\longmapsto} \ket{a}_{\cal I}\ket{\psi_a}_{\cal Q}\ket{\psi_a}_{\cal R}\ket{1}_{\cal F}\ket{\lambda_a}_{\cal C}\ket{0}_{{\cal Z}''}
\overset{U_2}{\longmapsto} \ket{a}_{\cal I}\ket{\psi_a}_{\cal Q}\ket{0}_{\cal R}\ket{0}_{\cal F}\ket{0}_{\cal C}\ket{0}_{{\cal Z}''},$$
with transduction complexity $W(S_{\rm prep})\leq W(S_1)+W(S_2)=O(1/\delta)$. By linearity, this holds on all of ${\cal I}\otimes\mathrm{span}\{\ket{0}\}$, where $\ket{0}$ is on all other registers. These are admissible states of the composition, since $U_1$ maps them into the admissible states of $S_2$, which, by \Cref{claim:inverse}, are the images of the admissible states of \Cref{lem:Samp}, tensored with ${\cal Q}$.

By \Cref{thm:seq-composition}, the public space of the composition is the public space of $S_1$ and $S_2$ tensored with $\mathrm{span}\{\ket{0}_{\cal T}\}$, for a single-qubit register ${\cal T}$. The admissible states above and their images have $\ket{0}$ in ${\cal Z}'\defeq{\cal R}\otimes{\cal F}\otimes{\cal C}\otimes{\cal Z}''\otimes{\cal T}$. So by \Cref{rem:restrict}, we can restrict the public space to ${\cal I}\otimes{\cal Q}\otimes\mathrm{span}\{\ket{0}_{{\cal Z}'}\}$, which gives item 1.
\end{proof}

\subsubsection{A transducer for $\ket{\psi_a}\ket{0}\mapsto\ket{\psi_a}\ket{a}$} \label{sec:psi_a.0-psi_a.a}

In this section we will describe a transducer for the map $\ket{\psi_a}\ket{0}\mapsto \ket{\psi_a}\ket{a}$, for $a\in\{0,\dots,N-1\}$. 
As before, it is easy to approximate this map using ${\sf UCOPY}$ and $\tilde U^\dagger$:
\begin{equation}\label{eq:A-prime}
A':\ket{\psi_a}\ket{0}{\ket{0}_{\cal N}}\overset{{\sf UCOPY}}{\longmapsto}\ket{\psi_a}\ket{\psi_a}{\ket{0}_{\cal N}} \overset{\tilde{U}^\dagger}{\mapsto}\ket{\psi_a}\tilde{U}^\dagger\ket{\psi_a}{\ket{0}_{\cal N}},
\end{equation}
where we know, by \eqref{eq:ancilla-fidelity}:
$$|{(\bra{a}\otimes\bra{0}_{\cal N})\tilde{U}^\dagger(\ket{\psi_a}\otimes\ket{0}_{\cal N})}|^2\geq\frac{1}{2}+\delta,$$
so measuring the second register of the final state of \Cref{eq:A-prime} yields $a$ with probability at least $\frac12+\delta$. Since $a$ is just a classical string, we can purify this map directly using \Cref{thm:string-purifier}. 

\begin{corollary}\label{cor:readout}
There is a transducer {$S_{\rm read}$}, acting on
registers ${\cal I},{\cal Q}\equiv\mathbb{C}^N$, and ${\cal Z}''$, where ${\cal Z}''$ consists of several sub-registers including one counter and $O(\log N+r)$ additional qubits, such that:
\begin{enumerate}
\item its public space is ${\cal H}={\cal I}\otimes {\cal Q}\otimes\mathrm{span}\{\ket{0}_{{\cal Z}''}\}$, with admissible states ${\cal H}_{\rm adm}=\mathrm{span}\{\ket{0}_{\cal I}\}\otimes{\cal Q}\otimes\mathrm{span}\{\ket{0}_{{\cal Z}''}\}$;
\item for every $a\in\{0,\dots,N-1\}$ it exactly performs the transduction
$$
\ket{0}_{\cal I}\ket{\psi_a}_{\cal Q}\ket{0}_{{\cal Z}''}\;\rightsquigarrow\;\ket{a}_{\cal I}\ket{\psi_a}_{\cal Q}\ket{0}_{{\cal Z}''}
$$
with transduction complexity $O(1/\delta)$;
\item $S_{\rm read}$ makes $O(1)$ controlled calls to each of
${\sf UCOPY}$, ${\sf UCOPY}^\dagger$, $\tilde U$ and $\tilde U^\dagger$; $O(1)$ counter steps and counter controls; and $O(\log N+r)$ additional gates.
\end{enumerate}
\end{corollary}
\begin{proof}
We apply \Cref{thm:string-purifier} with oracle $O\defeq A'$, where $A'$ is as in \Cref{eq:A-prime}, applied to ${\cal Q}\otimes {\cal R}'$ for ${\cal Q}\equiv {\cal R}'\equiv \mathbb{C}^N$. Its auxiliary register ${\cal Q}$ (${\cal Y}$ in \Cref{thm:string-purifier}) has orthonormal basis $B_{\cal Q}=\{\ket{\psi_a}\}_a$, ${\cal R}'$ is its answer register (${\cal A}$ in \Cref{thm:string-purifier}) and its workspace ${\cal W}$ is the ancilla register ${\cal N}$ of $\tilde U^\dagger$. Since $N$ is a power of 2 (\Cref{sec:power-of-two}), ${\cal R}'$ is a register of $\log N$ qubits and $a$ is a string of $\log N$ bits, as \Cref{thm:string-purifier} requires. As argued below \Cref{eq:A-prime}, $A'$ implements a map of the form $O$ in \Cref{eq:O-string-purifier} expected by \Cref{thm:string-purifier}, with $b(a)=a$. Thus, by \Cref{thm:string-purifier}, letting $S_{\rm read}=S_{\rm pur}(A')$ -- which uses additional registers: a counter ${\cal C}''$, a qubit register ${\cal B}$, and ${\cal I}\equiv {\cal R}'$ playing the role of ${\cal A}'$ -- the transduction action of $S_{\rm read}$ is exactly
$$\ket{\psi_a}_{\cal Q}\ket{0}_{{\cal I}}\ket{0}_{{\cal C}''{\cal R}'{{\cal W}}{\cal B}}\rightsquigarrow \ket{\psi_a}_{\cal Q}\ket{a}_{{\cal I}}\ket{0}_{{\cal C}''{\cal R}'{{\cal W}}{\cal B}}$$
for all $a\in\{0,\dots,N-1\}$, as claimed, with transduction complexity $O(1/\delta)$, establishing item 2, with ${\cal Z}''={\cal C}''\otimes{\cal R}'\otimes{\cal W}\otimes{\cal B}$. The public space of \Cref{thm:string-purifier} contains the one in item 1, which contains ${\cal H}_{\rm adm}$ and its image, so item 1 follows by \Cref{rem:restrict}.

For item 3, by \Cref{thm:string-purifier}, $S_{\rm pur}(A')$ makes $O(1)$ controlled calls to each of $A'$ and ${A'}^\dagger$, for a total of $O(1)$ controlled calls to each of ${\sf UCOPY}$, ${\sf UCOPY}^\dagger$, $\tilde U$ and $\tilde U^\dagger$; 4 counter steps and $O(1)$ counter controls; and $O(\log N+\log\dim {\cal W})=O(\log N+r)$ additional gates.
\end{proof}

\subsubsection{Final composition}\label{sec:final-comp}

We can now conclude the proof of \Cref{thm:main}, by sequentially composing $S_{\rm prep}$ from \Cref{lem:prep} with the inverse of $S_{\rm read}$ from \Cref{cor:readout} and a swap.

Let $S_1\defeq S_{\rm prep}\otimes I_{{\cal Z}''}$ where $S_{\rm prep}$ is the transducer from \Cref{lem:prep} acting on ${\cal I}\otimes{\cal Q}\otimes{\cal Z}'$, with public space ${\cal H}_1={\cal I}\otimes{\cal Q}\otimes\mathrm{span}\{\ket{0}_{{\cal Z}'}\}\otimes {\cal Z}''$. Letting its admissible states be ${\cal H}_{1,{\rm adm}}\defeq {\cal I}\otimes \mathrm{span}\{\ket{0}_{{\cal Q}{\cal Z}'{\cal Z}''}\}$, its transduction action is, for all $a\in\{0,\dots,N-1\}$:
$$U_1:\ket{a}_{\cal I}\ket{0}_{\cal Q}\ket{0}_{{\cal Z}'}\ket{0}_{{\cal Z}''}\mapsto \ket{a}_{\cal I}\ket{\psi_a}_{\cal Q}\ket{0}_{{\cal Z}'}\ket{0}_{{\cal Z}''}$$
with transduction complexity $O(1/\delta)$. By \Cref{rem:restrict}, we can restrict the public space of $S_1$ to the subspace ${\cal H}'\defeq {\cal I}\otimes{\cal Q}\otimes\mathrm{span}\{\ket{0}_{{\cal Z}'{\cal Z}''}\}$, which contains ${\cal H}_{1,{\rm adm}}$ and its image under $U_1$, without increasing $W(S_1)$.

Let $S_2\defeq S_{\rm read}^\dagger\otimes I_{{\cal Z}'}$ where $S_{\rm read}$ is the transducer from \Cref{cor:readout} acting on ${\cal I}\otimes {\cal Q}\otimes {\cal Z}''$, with public space ${\cal H}_2={\cal I}\otimes {\cal Q}\otimes {\cal Z}'\otimes \mathrm{span}\{\ket{0}_{{\cal Z}''}\}$. Letting its admissible states be ${\cal H}_{2,{\rm adm}}\defeq \mathrm{span}\{\ket{a}_{\cal I}\ket{\psi_a}_{\cal Q}\}_{a=0}^{N-1}\otimes\mathrm{span}\{\ket{0}_{{\cal Z}'{\cal Z}''}\}$,  its transduction action is, for all $a\in\{0,\dots,N-1\}$:
$$U_2:\ket{a}_{\cal I}\ket{\psi_a}_{\cal Q}\ket{0}_{{\cal Z}'}\ket{0}_{{\cal Z}''}
\mapsto \ket{0}_{\cal I}\ket{\psi_a}_{\cal Q}\ket{0}_{{\cal Z}'}\ket{0}_{{\cal Z}''}$$
with transduction complexity $O(1/\delta)$. By \Cref{rem:restrict}, we can restrict the public space of $S_2$ to the subspace ${\cal H}'={\cal I}\otimes{\cal Q}\otimes\mathrm{span}\{\ket{0}_{{\cal Z}'{\cal Z}''}\}$ (as in the case of $S_1$), which contains ${\cal H}_{2,{\rm adm}}$ and its image under $U_2$, without increasing $W(S_2)$.

Let $S$ be the sequential composition of $S_1$ and $S_2$ using \Cref{thm:seq-composition}. The public spaces of both $S_1$ and $S_2$ have been restricted to the same ${\cal H}'$. The public space of ${S}$ is then 
$${\cal H}'\otimes \mathrm{span}\{\ket{0}_{\cal T'}\}={\cal I}\otimes{\cal Q}\otimes\mathrm{span}\{\ket{0}_{{\cal Z}'{\cal Z}''{\cal T'}}\}$$
for a single-qubit register ${\cal T}'$, with admissible states:
$${\cal H}_{\rm adm}=({\cal H}_{1,{\rm adm}}\cap U_1^\dagger({\cal H}_{2,{\rm adm}}))\otimes\mathrm{span}\{\ket{0}_{\cal T'}\}={\cal I}\otimes\mathrm{span}\{\ket{0}_{{\cal Q}{\cal Z}'{\cal Z}''{\cal T'}}\}$$
and transduction action $U_S=U_2U_1$, so for all $a\in \{0,\dots,N-1\}$,
$$U_S:\ket{a}_{\cal I}\ket{0}_{\cal Q}\ket{0}_{{\cal Z}'}\ket{0}_{{\cal Z}''}\ket{0}_{\cal T'}\mapsto \ket{0}_{\cal I}\ket{\psi_a}_{\cal Q}\ket{0}_{{\cal Z}'}\ket{0}_{{\cal Z}''}\ket{0}_{\cal T'}$$
with transduction complexity $W(S)\leq W(S_1)+W(S_2)=O(1/\delta)$. 

Finally, we let $S_U$ be the composition of $S$ with a unitary that swaps the registers ${\cal I}$ and ${\cal Q}$, controlled on being in the public space of $S$, which is 0 in every other register. Then by \Cref{rem:public}, the transduction action of $S_U$ is 
$$\ket{a}_{\cal I}\ket{0}_{\cal Q}\ket{0}_{{\cal Z}'}\ket{0}_{{\cal Z}''}\ket{0}_{\cal T'}\mapsto \ket{\psi_a}_{\cal I}\ket{0}_{\cal Q}\ket{0}_{{\cal Z}'}\ket{0}_{{\cal Z}''}\ket{0}_{\cal T'}$$
with transduction complexity $O(1/\delta)$, establishing item 2 for ${\cal Z}={\cal Q}{\cal Z}'{\cal Z}''{\cal T'}$.
Using \Cref{rem:public}, $S_U$ has the same public space and admissible states as $S$, but we can restrict the public space to the admissible space, which maps to itself under the above transduction action, establishing item~1. 

For item~3, by \Cref{thm:seq-composition}, $S_U$ uses one controlled call to each of $S_{\rm prep}$ and $(S_{\rm read})^\dagger$, a swap of ${\cal I}$ and ${\cal Q}$, and $O(1)$ checks of whether {${\cal Z}'{\cal Z}''{\cal T'}$} is $\ket{0}$, each of which costs $O(\log N+r)$ gates and $O(1)$ counter controls. By \Cref{lem:prep,cor:readout}, this is a total of $O(1)$ controlled calls to each of $\tilde U$, $\tilde U^\dagger$, ${\sf UCOPY}$ and ${\sf UCOPY}^\dagger$; $O(1)$ counter steps and counter controls; and $O(\log N+r)$ additional gates. In the $D$-level truncation $S_U^{[D]}$, each counter step and counter control costs $O(\log D)$ gates, and each counter has $O(\log D)$ qubits, so $S_U^{[D]}$ uses $O(\log N+r+\log D)$ additional gates and $O(\log N+r+\log D)$ qubits. Since $S_U$ uses some constant number $m=O(1)$ counter steps, by \Cref{claim:truncation}, $S_U^{[D]}$ is an exact {$(D,m)$}-truncation.

\subsection{Application to $\QFT_{q}$}{\label{sec:application}}

We will apply \Cref{thm:main} to $\QFT_q$. Again we let $\QFT_q \ket{a} = \ket{\psi_{q,a}} = \frac{1}{\sqrt{q}}\sum_{b=0}^{q-1}\omega_q^{ab}\ket{b}$ for all $a < q$. One requirement of \Cref{thm:main} is a unitary ${\sf FCOPY}$ on $\mathbb{C}^q\otimes\mathbb{C}^q$ that copies Fourier states, acting, for all $a\in\{0,\dots,q-1\}$, as: 
$${\sf FCOPY}:\ket{\psi_{q,a}}\ket{0}\mapsto\ket{\psi_{q,a}}\ket{\psi_{q,a}}.$$
We can implement this unitary by applying $\Unif_q$, which makes a uniform superposition over $\{0,\dots,q-1\}$, to the second register, followed by controlled decrement $\CDec_q$ (see \Cref{eq:CDec_q}) on both registers, as we make precise in the following lemma. 

\begin{lemma}\label{lem:fourier-copy}
For all $a\in\{0,\dots,q-1\}$, we have ${\sf FCOPY}\ket{\psi_{q,a}}\ket{0}=\ket{\psi_{q,a}}\ket{\psi_{q,a}}$. This unitary ${\sf FCOPY}$ can be implemented using $O(\log q)$ gates.
\end{lemma}
\begin{proof}
For any $a\in\{0,\dots,q-1\}$, by first applying ${\sf Unif}_q$ on the second register and then applying ${\sf CDec}_q$ we get:
\begin{align*}
\CDec_q\,(I\otimes\Unif_q)\,\ket{\psi_{q,a}}\ket{0}
&=\CDec_q\,\frac1q\sum_{x,y=0}^{q-1}\omega_q^{ax}\ket{x}\ket{y}\\
&=\frac1q\sum_{x,y=0}^{q-1}\omega_q^{ax}\ket{x-y\bmod q}\ket{y}.
\end{align*}
We now substitute $x'=x-y\bmod q$, so that $x=(x'+y)\bmod q$. Since $\omega_q^q=1$, the sum becomes
\begin{align*}
\frac1q\sum_{x',y=0}^{q-1}\omega_q^{a((x'+y)\bmod q)}\ket{x'}\ket{y}
&=\frac1q\sum_{x',y=0}^{q-1}\omega_q^{ax'}\omega_q^{ay}\ket{x'}\ket{y}
=\ket{\psi_{q,a}}\ket{\psi_{q,a}}.
\end{align*}
Each of $\Unif_q$ and $\CDec_q$ can be implemented using $O(\log q)$ gates, as discussed at the beginning of  \Cref{sec:warm-up}.
\end{proof}
For the second requirement of \Cref{thm:main}, we will assume access to an approximation $\widetilde{\QFT}_q$ such that:
\begin{enumerate}
    \item there exists a constant $\delta \in (0,\frac{1}{2}]$ such that for all $a\in\{0,\dots,q-1\}$, 
    \[
    \big|\big(\bra{\psi_{q,a}}\otimes\bra{0}_{\cal N}\big)\,\widetilde{\QFT}_q\,\big(\ket{a}\otimes\ket{0}_{\cal N}\big)\big|^2\geq\frac12+\delta,
    \]
     where ${\cal N}$ is the ancilla register of $\widetilde{\QFT}_q$ which contains $O(\log q)$ qubits;
    \item $\widetilde{\QFT}_q$ can be implemented using $\tilde{\textbf{Q}}'_q\geq \log q$ gates.
\end{enumerate}
For any $\delta\leq 0.43$, we have $\tilde{\textbf{Q}}'_q\leq\tilde{\textbf{Q}}_q$, for $\tilde{\textbf{Q}}_q$ as defined in \Cref{sec:kitaev}. Indeed, if $\widetilde{\QFT}_q$ approximates $\QFT_q$ to within $\frac14$ in operator norm, including its ancillas, then by the argument of \Cref{rem:informal}, the left-hand side of the first assumption is at least $(1-\frac12(\frac14)^2)^2=(\frac{31}{32})^2>0.93$.

\noindent Equipped with ${\sf FCOPY}$ and $\widetilde{\QFT}_q$, we can now apply \Cref{thm:main}.

\begin{corollary}\label{cor:qft-generic}
Let $q\geq 2$, and let $\widetilde{\QFT}_q$ be an approximation of $\QFT_q$ that satisfies the two assumptions above for some $\tilde{\textbf{Q}}'_q$. There is a transducer $S_{\QFT,q}$ that acts on ${\cal I}\otimes{\cal Z}$, where ${\cal Z}$ consists of several sub-registers including three counters and $O(\log q)$ additional qubits, and ${\cal I}\equiv\mathbb{C}^q$, such that:
\begin{enumerate}
\item its public space is ${\cal I}\otimes\mathrm{span}\{\ket{0}_{\cal Z}\}$;
\item for every $a\in\{0,\dots,q-1\}$, it exactly performs the transduction
\[
\ket{a}_{\cal I}\ket{0}_{\cal Z}\rightsquigarrow\QFT_q\ket{a}_{\cal I}\ket{0}_{\cal Z}
\]
with transduction complexity $O(1)$;
\item there is a constant $m$ such that for every $D\geq 1$, $S^{[D]}_{\QFT,q}$ is an exact $(D,m)$-truncation of $S_{\QFT,q}$ that can be implemented using $O(\tilde{\textbf{Q}}'_q+\log D)$ gates.
\end{enumerate}
\end{corollary}
\begin{proof}
We apply \Cref{thm:main} with $N=q$, $U=\QFT_q$ and $\tilde U=\widetilde{\QFT}_q$. For ${\sf UCOPY}$ we take ${\sf FCOPY}$. Items 1 and 2 follow directly using $1/\delta=O(1)$. For item 3, we use the fact that $\tilde{U}$ can be implemented in $O(\tilde{\textbf{Q}}'_q)$ gates, by assumption, and ${\sf UCOPY}$ can be implemented in $O(\log q)$ gates by \Cref{lem:fourier-copy}, and $\log q = O(\tilde{\textbf{Q}}'_q)$, also by assumption.
\end{proof}

So for any choice of $D$, $S^{[D]}_{\QFT,q}$ costs $O(1)$ calls to ${\widetilde{\QFT}_q}$ and its inverse, plus $O(\log q+\log D)$ gates. By \Cref{lem:exact-truncation}, $S^{[D]}_{\QFT,q}$ behaves exactly like $S_{\QFT,q}$ in the algorithm of \Cref{thm:transduction-alg} with $K<D/m$ calls. We can therefore take $D=O(K)$, so that the truncation adds only $O(\log K)$ gates and qubits.

\bibliographystyle{alpha}
\bibliography{refs}

\newcommand{\lName}{1}\newcommand{\arxiv}[1]{arXiv: \href{https://arxiv.org/abs/#1}{\ttfamily{#1}}\removefirstdot}\newcommand{\arXiv}[1]{arXiv: \href{https://arxiv.org/abs/#1}{\ttfamily{#1}}\removefirstdot}\def\removefirstdot#1{\if.#1{}\else#1\fi}\providecommand{\multiletter}[1]{#1}\renewcommand{\multiletter}[1]{#1}\DeclareRobustCommand{\dutchPrefix}[2]{#2}\providecommand{\dutchPrefix}[2]{#2}\renewcommand{\dutchPrefix}[2]{#2}\newcommand{\skp}[3]{#2}\newcommand{\focs }[1]{\if\lName1\skp{ }{Proceedings of the #1 {IEEE} Symposium on Foundations of Computer Science ({FOCS})}{ }\else{FOCS}\fi}\newcommand{\stoc }[1]{\if\lName1\skp{ }{Proceedings of the #1 {ACM} Symposium on the Theory of Computing ({STOC})}{ }\else{STOC}\fi}\newcommand{\soda }[1]{\if\lName1\skp{ }{Proceedings of the #1 {ACM-SIAM} Symposium on Discrete Algorithms ({SODA})}{ }\else{SODA}\fi}\newcommand{\stacs }[1]{\if\lName1\skp{ }{Proceedings of the #1 Symposium on Theoretical Aspects of Computer Science ({STACS})}{
  }\else{STACS}\fi}\newcommand{\itcs }[1]{\if\lName1\skp{ }{Proceedings of the #1 Innovations in Theoretical Computer Science Conference (ITCS)}{ }\else{ITCS}\fi}\newcommand{\fsttcs }[1]{\if\lName1\skp{ }{Proceedings of the #1 International Conference on Foundations of Software Technology and Theoretical Computer Science (FSTTCS)}{ }\else{FSTTCS}\fi}\newcommand{\mfcs }[1]{\if\lName1\skp{ }{Proceedings of the #1 International Symposium on Mathematical Foundations of Computer Science ({MFCS})}{ }\else{MFCS}\fi}\newcommand{\ccc }[1]{\if\lName1\skp{ }{Proceedings of the #1 {IEEE} Conference on Computational Complexity ({CCC})}{ }\else{CCC}\fi}\newcommand{\isit }[1]{\if\lName1\skp{ }{Proceedings of the #1 {IEEE} International Symposium on Information Theory ({ISIT})}{ }\else{ISIT}\fi}\newcommand{\colt }[1]{\if\lName1\skp{ }{Proceedings of the #1 Conference On Learning Theory (COLT)}{ }\else{COLT}\fi}\newcommand{\nips }[1]{\if\lName1\skp{ }{Advances in Neural Information Processing Systems #1 ({NIPS})}{
  }\else{NIPS}\fi}\newcommand{\aistats }[1]{\if\lName1\skp{ }{Proceedings of the #1 International Conference on Artificial Intelligence and Statistics ({AISTATS})}{ }\else{AISTATS}\fi}\newcommand{\icml }[1]{\if\lName1\skp{ }{Proceedings of the #1 International Conference on Machine Learning (ICML)}{ }\else{ICML}\fi}\newcommand{\icalp }[1]{\if\lName1\skp{ }{Proceedings of the #1 International Colloquium on Automata, Languages, and Programming (ICALP)}{ }\else{ICALP}\fi}\newcommand{\esa }[1]{\if\lName1\skp{ }{Proceedings of the #1 Annual European Symposium on Algorithms (ESA)}{ }\else{ESA}\fi}\newcommand{\tqc }[1]{\if\lName1\skp{ }{Proceedings of the #1 Conference on the Theory of Quantum Computation, Communication, and Cryptography (TQC)}{}\else{TQC}\fi}\newcommand{\jacm }{\if\lName1\skp{ }{Journal of the ACM}{ }\else{J. ACM}\fi}\newcommand{\acmta }{\if\lName1\skp{ }{ACM Transactions on Algorithms}{ }\else{{ACM} Tr. Alg}\fi}\newcommand{\acmtct }{\if\lName1\skp{ }{ACM Transactions on Computation Theory}{
  }\else{ACM Tr. Comp. Th.}\fi}\newcommand{\jams }{\if\lName1\skp{ }{Journal of the AMS}{ }\else{J. AMS}\fi}\newcommand{\pams }{\if\lName1\skp{ }{Proceedings of the AMS}{ }\else{Proc. AMS}\fi}\newcommand{\linalgappl }{\if\lName1\skp{ }{Linear Algebra and its Applications}{ }\else{Lin. Alg. \& App.}\fi}\newcommand{\jalgo }{\if\lName1\skp{ }{Journal of Algorithms}{ }\else{J. Alg.}\fi}\newcommand{\jcss }{\if\lName1\skp{ }{Journal of Computer and System Sciences}{ }\else{J. Comp. Sys. Sci.}\fi}\newcommand{\cc }{\if\lName1\skp{ }{Computational Complexity}{ }\else{Comp. Comp.}\fi}\newcommand{\algor }{\if\lName1\skp{ }{Algorithmica}{ }\else{Alg.}\fi}\newcommand{\comb }{\if\lName1\skp{ }{Combinatorica}{ }\else{Comb.}\fi}\newcommand{\cacm }{\if\lName1\skp{ }{Communications of the ACM}{ }\else{Comm. ACM}\fi}\newcommand{\sigart }{\if\lName1\skp{ }{SIGART Bulletin}{ }\else{SIGART Bull.}\fi}\newcommand{\sigactn }{\if\lName1\skp{ }{SIGACT News}{ }\else{SIGACT News}\fi}\newcommand{\eatcsbul }{\if\lName1\skp{ }{Bulletin of
  the {EATCS}}{ }\else{Bull. {EATCS}}\fi}\newcommand{\siamrev }{\if\lName1\skp{ }{SIAM Review}{ }\else{SIAM Rev.}\fi}\newcommand{\siamjc }{\if\lName1\skp{ }{SIAM Journal on Computing}{ }\else{SIAM J. Comp.}\fi}\newcommand{\siamjo }{\if\lName1\skp{ }{SIAM Journal on Optimization}{ }\else{SIAM J. Opt.}\fi}\newcommand{\siamjdm }{\if\lName1\skp{ }{SIAM Journal on Discrete Mathematics}{ }\else{SIAM J. Disc. Math.}\fi}\newcommand{\siamjnum }{\if\lName1\skp{ }{SIAM Journal on Numerical Analysis}{ }\else{SIAM J. Num. Anal.}\fi}\newcommand{\siamjmathanal }{\if\lName1\skp{ }{SIAM Journal on Mathematical Analysis}{ }\else{SIAM J. Math. Anal.}\fi}\newcommand{\discmath }{\if\lName1\skp{ }{Discrete Mathematics}{ }\else{Disc. Math.}\fi}\newcommand{\das }{\if\lName1\skp{ }{Discrete Applied Mathematics}{ }\else{Disc. App. Math.}\fi}\newcommand{\amatstat }{\if\lName1\skp{ }{Annals of Mathematical Statistics}{ }\else{Ann. Math. Stat.}\fi}\newcommand{\rms }{\if\lName1\skp{ }{Russian Mathematical Surveys}{ }\else{Russ. Math.
  Surv.}\fi}\newcommand{\invmath }{\if\lName1\skp{ }{Inventiones Mathematicae}{ }\else{Inv. Math.}\fi}\newcommand{\jnumber }{\if\lName1\skp{ }{Journal of Number Theory}{ }\else{J. Num. Th.}\fi}\newcommand{\toc }{\if\lName1\skp{ }{Theory of Computing}{ }\else{Th. Comp.}\fi}\newcommand{\cjtcs }{\if\lName1\skp{ }{Chicago Journal of Theoretical Computer Science}{}\else{Chic. J. Th. Comp. Sci.}\fi}\newcommand{\tocsys }{\if\lName1\skp{ }{Theory of Computing Systems}{}\else{Theory Comput. Syst.}\fi}\newcommand{\quantum }{\if\lName1\skp{ }{{Quantum}}{ }\else{Quant.}\fi}\newcommand{\cmp }{\if\lName1\skp{ }{Communications in Mathematical Physics}{ }\else{Comm. Math. Phys.}\fi}\newcommand{\jmp }{\if\lName1\skp{ }{Journal of Mathematical Physics}{ }\else{J. Math. Phys.}\fi}\newcommand{\rspa }{\if\lName1\skp{ }{Proceedings of the Royal Society A}{ }\else{Proc. Roy. Soc. A}\fi}\newcommand{\qic }{\if\lName1\skp{ }{Quantum Information and Computation}{ }\else{Quant. Inf. \& Comp.}\fi}\newcommand{\physrev }{\if\lName1\skp{
  }{Physical Review}{ }\else{Phys. Rev.}\fi}\newcommand{\pra }{\if\lName1\skp{ }{Physical Review A}{ }\else{Phys. Rev. A}\fi}\newcommand{\prb }{\if\lName1\skp{ }{Physical Review B}{ }\else{Phys. Rev. B}\fi}\newcommand{\pre }{\if\lName1\skp{ }{Physical Review E}{ }\else{Phys. Rev. E}\fi}\newcommand{\prr }{\if\lName1\skp{ }{Physical Review Research}{ }\else{Phys. Rev. Research}\fi}\newcommand{\prx }{\if\lName1\skp{ }{Physical Review X}{ }\else{Phys. Rev. X}\fi}\newcommand{\prl }{\if\lName1\skp{ }{Physical Review Letters}{ }\else{Phys. Rev. Lett.}\fi}\newcommand{\njp }{\if\lName1\skp{ }{New Journal of Physics}{ }\else{New J. Phys.}\fi}\newcommand{\prapp }{\if\lName1\skp{ }{Physical Review Applied}{ }\else{Phys. Rev. Appl.}\fi}\newcommand{\physrep }{\if\lName1\skp{ }{Physics Reports}{ }\else{Phys. Rep.}\fi}\newcommand{\rmp }{\if\lName1\skp{ }{Reviews of Modern Physics}{ }\else{Rev. Mod. Phys. }\fi}\newcommand{\phystoday }{\if\lName1\skp{ }{Physics Today}{ }\else{Phys. Today}\fi}\newcommand{\physics
  }{\if\lName1\skp{ }{Physics}{ }\else{Phys.}\fi}\newcommand{\nature }{\if\lName1\skp{ }{Nature}{ }\else{Nat.}\fi}\newcommand{\natcomm }{\if\lName1\skp{ }{Nature Communications}{ }\else{Nat. Comm.}\fi}\newcommand{\natphys }{\if\lName1\skp{ }{Nature Physics}{ }\else{Nat. Phys.}\fi}\newcommand{\npjqi }{\if\lName1\skp{ }{npj Quantum Information}{ }\else{npj Quant. Inf.}\fi}\newcommand{\scirep }{\if\lName1\skp{ }{Scientific Reports}{ }\else{Sci. Rep.}\fi}\newcommand{\science }{\if\lName1\skp{ }{Science}{ }\else{Sci.}\fi}\newcommand{\jpa }{\if\lName1\skp{ }{Journal of Physics A: Mathematical and Theoretical}{ }\else{J. Phys. A}\fi}\newcommand{\ijtp }{\if\lName1\skp{ }{International Journal of Theoretical Physics}{ }\else{Int. J. Th. Phys.}\fi}\newcommand{\jmo }{\if\lName1\skp{ }{Journal of Modern Optics}{ }\else{J. Mod. Opt.}\fi}\newcommand{\jstatph }{\if\lName1\skp{ }{Journal of Statistical Physics}{ }\else{J. Stat. Phys.}\fi}\newcommand{\pnas }{\if\lName1\skp{ }{Proceedings of the National Academy of Sciences}{
  }\else{PNAS}\fi}\newcommand{\lncs }{\if\lName1\skp{ }{Lecture Notes in Computer Science}{ }\else{L. Notes Comp. Sci.}\fi}\newcommand{\lnai }{\if\lName1\skp{ }{Lecture Notes in Artificial Intelligence}{ }\else{L. Notes Art. Int.}\fi}\newcommand{\lnm }{\if\lName1\skp{ }{Lecture Notes in Mathematics}{ }\else{L. Notes Math.}\fi}\newcommand{\tams }{\if\lName1\skp{ }{Transactions of the American Mathematical Society}{ }\else{Trans. AMS}\fi}\newcommand{\ieeetit }{\if\lName1\skp{ }{{IEEE} Transactions on Information Theory}{ }\else{{IEEE} Trans. Inf. Th.}\fi}\newcommand{\iscs }{\if\lName1\skp{ }{International Series in Computer Science}{ }\else{Int. Ser. Comp. Sci.}\fi}\newcommand{\tocl }{\if\lName1\skp{ }{Theory of Computing Library}{ }\else{Th. Comp. Lib.}\fi}
\begin{thebibliography}{H{\dutchPrefix{Hoeven}{v}}dH21}

\bibitem[ACH03]{ahokas2003ComplexityQFT}
Graeme Ahokas, Richard Cleve, and Lisa Hales.
\newblock The complexity of quantum {F}ourier transforms and integer multiplication.
\newblock Research abstract, ERATO Conference on Quantum Information Science, 2003.

\bibitem[Aho04]{ahokas2004MScThesis}
Graeme~Robert Ahokas.
\newblock Improved algorithms for approximate quantum {F}ourier transforms and sparse {H}amiltonian simulations.
\newblock Master's thesis, University of Calgary, 2004.

\bibitem[BB19]{blais2019separation}
Eric Blais and Joshua Brody.
\newblock Optimal separation and strong direct sum for randomized query complexity.
\newblock In {\em \ccc{34th}}, pages 1--17, 2019.

\bibitem[BJ26]{belovs2024purifier}
Aleksandrs Belovs and Stacey Jeffery.
\newblock Space-efficient quantum error reduction without log factors.
\newblock {\em \quantum}, 10:2039, 2026.
\newblock \arxiv{2502.09249}.

\bibitem[BJY24]{belovs2024transducers}
Aleksandrs Belovs, Stacey Jeffery, and Duyal Yolcu.
\newblock Taming quantum time complexity.
\newblock {\em \quantum}, 8:1444, 2024.
\newblock \arxiv{2311.15873}.

\bibitem[BKLS23]{brody2023StrongXOR}
Joshua Brody, Jae~Tak Kim, Peem Lerdputtipongporn, and Hariharan Srinivasulu.
\newblock A strong {XOR} lemma for randomized query complexity.
\newblock {\em \toc}, 19(11):1--14, 2023.
\newblock \arxiv{2007.05580}.

\bibitem[CDKM04]{cuccaro2004newquantumripplecarryaddition}
Steven~A. Cuccaro, Thomas~G. Draper, Samuel~A. Kutin, and David~Petrie Moulton.
\newblock A new quantum ripple-carry addition circuit, 2004.
\newblock \arxiv{quant-ph/0410184}.

\bibitem[CEMM98]{cleve1997QAlgsRevisited}
Richard Cleve, Artur Ekert, Chiara Macchiavello, and Michele Mosca.
\newblock Quantum algorithms revisited.
\newblock {\em \rspa}, 454(1969):339--354, 1998.
\newblock \arxiv{quant-ph/9708016}.

\bibitem[Cop94]{coppersmith1994}
D.~Coppersmith.
\newblock An approximate {F}ourier transform useful in quantum factoring.
\newblock IBM Research Report RC19642, IBM Research, 1994.
\newblock \arxiv{quant-ph/0201067}.

\bibitem[CvD10]{Childs_2010}
Andrew~M. Childs and Wim van Dam.
\newblock Quantum algorithms for algebraic problems.
\newblock {\em Reviews of Modern Physics}, 82(1):1--52, January 2010.
\newblock \arxiv{0812.0380}.

\bibitem[CW00]{cleve2000fastparallelcircuitsquantum}
Richard Cleve and John Watrous.
\newblock Fast parallel circuits for the quantum {F}ourier transform, 2000.
\newblock \arxiv{quant-ph/0006004}.

\bibitem[Hal02]{hales2002PhDThesis}
Lisa~Ruth Hales.
\newblock {\em The quantum {F}ourier transform and extensions of the {A}belian hidden subgroup problem}.
\newblock PhD thesis, University of California at Berkeley, 2002.
\newblock \arxiv{quant-ph/0212002}.

\bibitem[Har26]{harvey2026RecentlyProposed}
David Harvey.
\newblock On the recently proposed $o(n\log n)$ integer multiplication algorithm.
\newblock Note, October 20, 2026. \url{https://web.maths.unsw.edu.au/~davidharvey/research/subnlogn.pdf}, 2026.

\bibitem[HH00]{hales2000improved}
Lisa Hales and Sean Hallgren.
\newblock An improved quantum {F}ourier transform algorithm and applications.
\newblock In {\em Proceedings 41st Annual Symposium on Foundations of Computer Science}, pages 515--525. IEEE, 2000.

\bibitem[H{\dutchPrefix{Hoeven}{v}}dH21]{harvey2021IntegerMult}
David Harvey and Joris {\dutchPrefix{Hoeven}{v}}an~der Hoeven.
\newblock Integer multiplication in time ${O}(n\log n)$.
\newblock {\em Annals of Mathematics}, 193(2):563--617, 2021.

\bibitem[JSWdW26]{jeffery2026groundStatePrep}
Stacey Jeffery, Rolando~D. Somma, Freek Witteveen, and Ronald de~Wolf.
\newblock Optimal ground-state preparation with a guiding state, 2026.
\newblock \arxiv{2609.38091}.

\bibitem[JW26]{jeffery2026groundStateEnergy}
Stacey Jeffery and Freek Witteveen.
\newblock Optimal quantum algorithm for ground-state energy estimation with a guiding state, 2026.
\newblock \arxiv{2608.24494}.

\bibitem[Kit96]{kitaev1996PhaseEst}
Alexei~Y. Kitaev.
\newblock Quantum measurements and the {A}belian stabilizer problem.
\newblock {\em ECCC}, TR96-003, 1996.
\newblock \arxiv{quant-ph/9511026}.

\bibitem[KMPS26]{kayal2026QFTFromMultiplication}
Chandrima Kayal, Rajat Mittal, Manaswi Paraashar, and Nitin Saurabh.
\newblock Improved exact and approximate quantum {F}ourier transforms from multiplication, 2026.
\newblock \arxiv{2611.06341}.

\bibitem[KW25]{kuo2025QuantumBluestein}
Nan-Hong Kuo and Renata Wong.
\newblock A quantum {B}luestein's algorithm for arbitrary-size quantum {F}ourier transform, 2025.
\newblock \arxiv{2512.15349}.

\bibitem[ME99]{mosca1999hiddensubgroupproblemeigenvalue}
Michele Mosca and Artur Ekert.
\newblock The hidden subgroup problem and eigenvalue estimation on a quantum computer, 1999.
\newblock \arxiv{quant-ph/9903071}.

\bibitem[MEB26a]{mele2026LinearQFT}
Antonio~A. Mele, Jens Eisert, and Lennart Bittel.
\newblock Approximate quantum {F}ourier transform with linear gate complexity, 2026.
\newblock \arxiv{2612.35432}.

\bibitem[MEB26b]{ailinearqftapprox}
Antonio~A. Mele, Jens Eisert, and Lennart Bittel.
\newblock Optimal approximate quantum fourier transform.
\newblock Hexagon preprint hexagon:2612.05861v1, 2026.

\bibitem[MZ03]{mosca2003exactquantumfouriertransforms}
Michele Mosca and Christof Zalka.
\newblock Exact quantum {F}ourier transforms and discrete logarithm algorithms, 2003.
\newblock \arxiv{quant-ph/0301093}.

\bibitem[NC00]{nielsen2002QCQI}
Michael~A. Nielsen and Isaac~L. Chuang.
\newblock {\em Quantum computation and quantum information}.
\newblock Cambridge University Press, 2000.

\bibitem[{Ope}26]{openai2026IntegerMultBelowNlogN}
{OpenAI}.
\newblock Integer multiplication below $n\log n$, 2026.
\newblock Preprint, September 23, 2026. \url{https://mathcommunity.github.io/oai-math-revised/papers/Integer-multiplication-below-n-log-n-September-23-2026/}.

\bibitem[Sho97]{shor1994Factoring}
Peter~W. Shor.
\newblock Polynomial-time algorithms for prime factorization and discrete logarithms on a quantum computer.
\newblock {\em \siamjc}, 26(5):1484--1509, 1997.
\newblock Earlier version in FOCS'94. \arxiv{quant-ph/9508027}.

\bibitem[SS71]{schoenhage1971Multiplication}
Arnold Sch{\"o}nhage and Volker Strassen.
\newblock Schnelle {M}ultiplikation gro{\ss}er {Z}ahlen.
\newblock {\em Computing}, 7(3--4):281--292, 1971.

\bibitem[SV24]{shukla2024uniform}
Alok Shukla and Prakash Vedula.
\newblock An efficient quantum algorithm for preparation of uniform quantum superposition states.
\newblock {\em Quantum Information Processing}, 23:38, 2024.
\newblock \arxiv{2306.11747}.

\end{thebibliography}

\end{document}